\documentclass[a4paper,fleqn,usenatbib]{mnras}
\usepackage[T1]{fontenc}
\usepackage{ae,aecompl}
\usepackage{amsmath}
\usepackage{amsfonts}
\usepackage{amssymb}
\usepackage{graphicx}
\usepackage{color,xcolor}

\def\aap{A$\&$A}

\def\apjl{ApJ Letters}
\def\apjs{ApJS}

\newcommand{\me}{\, {\rm M}_{\oplus}}
\newcommand{\msun}{\, {\rm M}_{\odot}}
\newcommand{\msunyr}{\, {\rm M}_{\odot}\,{\rm yr^{-1}}}
\newcommand{\rsun}{\, {\rm R}_{\odot}}
\newcommand{\au}{\, {\rm au}}
\newcommand{\ab}{\, a_{\rm b}}

\newcommand{\acav}{\, {r_{\rm c}}}
\newcommand{\ecav}{\, {e_{\rm c}}}
\newcommand{\rcavapo}{\, {r_{\rm c,a}}}

\defcitealias{Coleman23}{Paper I}

\title[Circumbinary planet formation with planetesimals]{Global N-body simulations of circumbinary planet formation around Kepler-16 and -34 analogues II: Exploring the planetesimal accretion scenario}
\author[G. A. L. Coleman et al]{Gavin A. L. Coleman$^1$\thanks{Email: gavin.coleman@qmul.ac.uk}, Richard P. Nelson$^1$ and Amaury H. M. J. Triaud$^2$\\
1. Astronomy Unit, Queen Mary University of London, Mile End Road, London, E1 4NS, UK\\
2. School of Physics and Astronomy, University of Birmingham, Edgbaston, Birmingham B15 2TT, UK}
\date{Accepted 2026 November 27. Received 2026 November 24; in original form 2026 September 17}
\pubyear{2026}
\begin{document}
\label{firstpage}
\pagerange{\pageref{firstpage}--\pageref{lastpage}}
\maketitle
\begin{abstract}
Space telescopes such as Kepler and TESS have revealed a growing population of circumbinary planets, planets orbiting a pair of stars, with the innermost members of these systems typically found close to the boundary of the zone of dynamical instability. This pile-up suggests that the observed orbits are shaped by how these planets form and migrate, yet how their solid cores accrete remains poorly understood. Previous N-body simulations found that the formation of such planets could be formed through the accretion of small pebbles at large distances from the central cavity, before then migrating to their observed locations. In this work, we instead explore the formation of circumbinary planets through planetesimal accretion. Using the \textsc{mercury6} N-body code coupled to a viscously evolving 1D circumbinary disc model, we include thousands of planetesimals with radii spanning 10 m to 10 km, subject to non-axisymmetric gas drag arising from the eccentric circumbinary disc, alongside prescriptions for photoevaporation, planet migration, and gas accretion.  Our results show that the observed circumbinary planets can be formed through the accretion of small planetesimals ($\le$100m), and that their resultant populations were similar to that which formed through pebble accretion. Conversely, larger planetesimals that are traditionally used in planetesimal accretion scenarios, i.e. either 1km or 10km in size, were mainly unable to reproduce the observed planets Kepler-16b and Kepler-34b, since they experienced insufficient gas drag to allow them to have favourable relative velocities with accreting planets. These results suggest that efficient planetesimal accretion in circumbinary discs requires small planetesimals, implying substantial collisional grinding must occur beyond what gravitational collapse models predict.
\end{abstract}
\begin{keywords}
planets and satellites: formation -- planet-disc interactions -- protoplanetary discs -- binaries:general.
\end{keywords}

\section{Introduction}
\label{sec:intro}

Through space telescopes such as \textit{Kepler} \citep{Borucki_kepler_release}, and \textit{TESS} \citep{TESS-Paper}, the number of confirmed circumbinary planets, those orbiting a pair of stars has significantly increased in the last fifteen years \citep[e.g. Kepler-16b, -34b, -35b, and TOI-1338b to name a few,][]{Doyle11,Welsh12,Kostov20,Standing23}. Additionally, dedicated observation programmes such as \textit{BEBOP} \citep{Martin19} have begun to further increase our knowledge of circumbinary planets \citep{Standing23,Sairam24, Baycroft25}. Whilst in most circumbinary systems only a single planet has been discovered to date, there are a couple of systems that contain multiple planets, Kepler-47 \citep{Orosz12_k47,Orosz19} and TOI-1338/BEBOP-1 \citep{Kostov20,Standing23}. Interestingly, in both, the systems with only a single planet and in multiple planet systems, the innermost planets have been found to be orbiting close to the zone of dynamical instability \citep{Holman99,Langford23}, a limit in a circumbinary system, within which lies an unstable region where orbiting objects would be excited on to eccentric orbits, leading to collisions with the central star, or ejection from the system. Such a pile-up of planets at the edge of the zone of dynamical instability appears to not be due to observational bias with the transit method, and instead hints at possible origins in how the planets form and evolve in these systems \citep{Martin14}. Attempts to form such planets include the \textit{in situ} model and one that involves concurrent growth and migration from further out in the system. Additionally, recent work has examined forming giant circumbinary planets through gravitational instability/disc fragmentation around more extended binary systems \citep{Teasdale24,Teasdale26}, finding that realistic circumbinary discs are able to form multiple objects per disc, with many in the planetary-mass regime, i.e. giant planets. Recently this scenario was proposed as a possible formation scenario for the observed giant planet ($m_{\rm p}\sim 13M_{\rm J}$ Delorme 1AB b \citep{Ringqvist23,Teasdale24}.

Research into the \textit{in situ} scenario has found that it suffers from a number of issues that likely hinder the formation of planets near the instability zone, where the innermost planets have been discovered. These obstacles include: gravitational interactions with non-axisymmetric features within circumbinary discs leading to large impact velocities between planetesimals \citep{Marzari08,Kley10}; differential pericentre alignment of eccentric planetesimals of different sizes that leads to corrosive collisions \citep{Scholl07}; excitation of planetesimal eccentricities through $N$-body interactions resulting in large relative velocities, which are disruptive for accretion onto planetary bodies \citep{Paardekooper12,Meschiari12a,Meschiari12b,Lines14,Bromley15}. Other work has explored how to overcome the problems with \textit{in situ} formation, including having extremely massive protoplanetary discs \citep{Marzari00,Martin13,Meschiari14,Rafikov15}, or if the fragments are reaccreted and form second or later generations of planetesimals \citep{Paardekooper10}. More recently, it has been shown that \textit{in situ} pebble accretion scenarios also suffer from difficulties because a parametric instability can generate hydrodynamical turbulence that stirs up pebbles, rendering pebble accretion onto planetary embryos inefficient \citep{Pierens20,Pierens21}.

An alternative to forming planets \textit{in situ} is to form them at large distances from the binary and allow them to migrate to their observed orbits. This has been shown in numerous works where migrating planets in circumbinary discs stall when they reach the central cavity \citep{Nelson03,Pierens07,Pierens08a,Pierens08b,Thun18}. The precise stopping location depends on parameters such as the planet mass. Giant planets are able to open a gap in the disc and circularize the eccentric inner cavity that is created by the binary. These planets tend to park closer to the binary \citep[although this increases the probability they may be ejected; ][]{Nelson03,Pierens08a,Thun18}. Lower mass planets migrate to the edge of the inner cavity where their migration ceases due to a strong corotation torque that counteracts the Lindblad torque \citep{Pierens07,Pierens08b}. The orbits of these low mass planets can then align with the inner eccentric disc and precess with it in a state of apsidal corotation \citep{Thun18}. However, it has also been shown that low mass planets migrating slowly through mean-motion resonances with the binary can be ejected from the systems under certain conditions \citep{Martin22}. Other works have found that the stopping locations and planet eccentricities are influenced by the mass of the discs that they form in \citep{Dunhill13}, by the effects of gas self-gravity on the disc structure \citep{Mutter17P}, or by the local dust-to-gas ratio close to the inner cavity \citep{Coleman22b}. More recently, \citet{Penzlin21} found that disc parameters including the viscosity parameter $\alpha$ and the disc aspect ratio $H/R$ also affect the stopping locations of migrating planets, mainly by permitting them to open partial gaps in the disc, forcing the disc to circularise and allowing the planets to migrate closer to the central binary. In attempting to match the locations of known circumbinary planets using hydrodynamical simulations, one outstanding problem has been to match systems such as Kepler-34b because the central cavity that forms is very large and eccentric in this case, causing simulated planets to park too far away from the central binary compared to what is observed \citep[e.g.][]{Pierens13, Penzlin21}.

As well as determining how planets migrate and evolve in circumbinary discs, there is also a question of whether planets form through the accretion of; small pebble sized objects known as pebble accretion \citep{OrmelKlahr2010,Lambrechts12,Johansen17}, larger agglomerations of meter--kilometer sized planetesimals known as planetesimal accretion \citep{Pollack}, or a mixture of the two. Around single stars, numerous works have explored these scenarios individually \citep[e.g.][]{Mord12a,Alibert13,Lambrechts14,Bitsch15} as well as combining them into a single planet formation model \citep{Coleman21,Coleman24FFP,Coleman26}. Additionally, other work has set out to compare and contrast the two accretion scenarios to determine how well they each perform at forming planets and planetary systems \citep{Coleman19,Brugger20}, where they found that both scenarios could form a wide diversity of planets from a wide range of initial parameters. However, the time that such planets formed and the initial disc parameters they formed from differed across the two scenarios, which would have implications on the properties of those planets, i.e. composition. Additionally, the planetesimal accretion scenarios in those works utilised small planetesimals, i.e. $\leq1 \rm km$, much smaller than the sizes that planetesimals are expected to form with through the gravitational collapses of dust and pebble clumps that develop in pressures bumps or via the streaming instability in protoplanetary discs \citep{Johansen12,Simon16,Simon17,Abod19,Li19,Liu20}.

Whilst such comparisons between pebble and planetesimal accretion scenarios have been performed for planets forming around single stars, only recently have such models been developed for circumbinary stars. To this end \citet{Coleman23}, hereafter \citetalias{Coleman23}, presented a global $N$-body planet formation model that includes prescriptions for pebble accretion, planet migration, gas accretion, and evolution of a circumbinary disc. They demonstrated that the model could form planets similar to Kepler-16b and Kepler-34b. That model was then utilised to provide a formation scenario for the recently discovered TOI-1338/BEBOP-1c \citep{Standing23,Coleman24}, where it was found that the cores of the observed planets in the TOI-1338/BEBOP-1 system could have formed through pebble accretion in the outer disc, before migrating to their observed orbits.

In this work we extend our previous study of circumbinary planet formation \citepalias{Coleman23}, to explore how the planets can form through the accretion of planetesimals instead of pebbles. We follow \citet{Coleman23} and use the N-body code \textsc{mercury6} \citep{Chambers,ChambersBinary} that is coupled to a viscously evolving 1D circumbinary gas disc model, along with prescriptions for photoevaporation, planet migration, gas accretion, and effects arising from interactions with a central binary. Within the simulations, we include thousands of planetesimals that experience non-axisymmetric gas drag due to the eccentric circumbinary disc, whilst they could also be accreted by interacting planets. Similar to \citetalias{Coleman23}, our models successfully produce Kepler-16b and Kepler-34b analogues via the accretion of small planetesimals ($\leq$1km either far from the central cavity, or through the disruption of migrating shepherded planetesimal rings as resonant convoys reach the outskirts of the cavity region.
However, our models struggle to form planets akin to Kepler-16b or Kepler-34b with larger planetesimals, e.g. 10km, those traditionally used planetesimal accretion scenarios.
The accretion scenarios presented here are similar to those found around single stars \citep[e.g.][]{ColemanNelson16,Coleman19}, and highlights that should planets form through planetesimal accretion, they must do so with small planetesimals. However their sizes are dissimilar to those that from through gravitational collapse \citep[e.g.][]{Li19}, which indicates that significant collisional grinding needs to occur in order for planetesimal accretion to be efficient. We additionally compare our results to that for the pebble accretion scenario \citepalias{Coleman23}, and find that the two scenarios yield similar outcomes when planetesimals are again small in nature.

This paper is organised as follows. Section \ref{sec:base_model} outlines the basic physical model as well as improvements due to planetesimals interacting within circumbinary discs. We then outline general simulation features and behaviours in Sect. \ref{sec:general}. In Sect. \ref{sec:results} we outline the results of our simulations for both Kepler-16 and Kepler-34, whilst simultaneously comparing them to previous results for the pebble accretion scenario. Finally, we discuss our results and draw conclusions in Sect. \ref{sec:conclusions}.

\section{Physical Model}
\label{sec:base_model}

The N-body simulations presented here were performed using the \textsc{mercury6} symplectic N-body integrator \citep{Chambers}, updated to accurately model planetary orbits around a pair of binary stars \citep{ChambersBinary}.
We utilise the `close-binary' algorithm described in \citet{ChambersBinary} that calculates the temporal evolution of the positions and velocities of each body in the simulations with respect to the centre of mass of the binary stars, subject to gravitational perturbations from both stars and other large bodies.
We also include in the model, prescriptions for the evolution of 1D circumbinary discs as well as disc-planet interactions.
With the disc model being 1D in nature, we also include prescriptions that take into account non-axisymmetric effects (i.e. a precessing eccentric inner disc cavity) due to the binary stars. The full model and the additional prescriptions due to the binary can be found in \citetalias{Coleman23} which we briefly discuss below, before detailing the additional processes that are new to the model in this paper. Like \citetalias{Coleman23}, we again explore circumbinary planet formation around Kepler-16 and Kepler-34, where the system parameters can be found in the top half of Table \ref{tab:sim_param}.

\subsection{Recap of the physical model}
The disc and planet formation models from \citetalias{Coleman23} contain the following elements.

(i) We solve the standard diffusion equation for a 1D viscous $\alpha$-disc model \citep{Shak,Lynden-BellPringle1974}.
We calculate the disc midplane temperatures by balancing black-body cooling against viscous heating, stellar irradiation from both stars, and background heating from the residual molecular cloud.
The background viscous parameter $\alpha_{\rm b} = 2 \times10^{-3}$ and is constant throughout most of the disc, but is adjusted close to the central stars to mimic the formation of an eccentric cavity region. When giant planets are present, tidal torques from the planets are applied to the disc leading to the opening of gaps \citep{LinPapaloizou86}.

(ii) The absorption of UV radiation by the disc can heat the gas above the local escape velocity, and hence drive photoevaporative winds.
To account for the radiation from the central stars we implemented a standard photoevaporative wind model \citep{Dullemond} where the wind is assumed to be launched thermally from the disc upper and lower surfaces beyond a critical radius that corresponds approximately to the thermal velocity being equal to the escape velocity.
We take the combined rate of UV ionising photons contributing to internal photoevaporation as being equal to $10^{42}\rm s^{-1}$.
Radiation launching photoevaporative winds from the disc surface layers do not only emanate from the central stars, but also from surrounding nearby stars in the local star-forming region.
To account for this external photoevaporation we include the models outlined in \citep{Matsuyama03} and assume that the mass-loss rate for a 100$\au$ disc is equal to $3\times10^{-8} \msunyr$, consistent with the rates found in \citet{Haworth23} for protoplanetary discs in low $G_0$ environments.

(iii) Eccentric cavities, arising because of the tidal torque from the central binary, have been seen in observations and numerical simulations of circumbinary discs \citep[e.g.][]{Artymowicz94,Dutrey94,Pierens13,Mutter17D,Thun17,Coleman22b}.
The shape and size of these cavities depends on the binary properties, i.e. mass ratio and eccentricity, and local disc properties such as the viscosity parameter $\alpha$ \citep{Kley19}.
The main effect of circumbinary disc cavities on planet formation is the creation of a planet migration trap as the corotation torque is increased due to the positive surface density gradient at the cavity edge.
To simulate the effects of an eccentric cavity in our 1D disc model, we ran 2D hydrodynamical simulations of circumbinary discs using \textsc{fargo3d} \citep{FARGO-3D-2016} to determine the cavity structure. In the 1D models, we simulate the azimuthally averaged surface density profile of the cavity by adjusting the viscosity parameter $\alpha$, whilst maintaining a constant gas flow rate through disc. This forms an inner cavity in the disc and leads to a buildup of material at the outer edge of the cavity, as required.

(iv) Using the above mentioned 2D hydrodynamical simulations, we take into account the precessing, eccentric nature of the inner disc cavity in 1D models through construction of 2D maps of the gravitational acceleration experienced by test particles embedded in the disc due to the non-axisymmetric density distribution. We also create maps of the gas surface densities and gas velocities.
These maps are used when integrating the equations of motion of planets and when calculating relative velocities between the gas and drifting planetesimals. These effects are mainly relevant near the cavity region.

(v) We use the torque formulae from \citet{pdk10,pdk11} to simulate type I migration due to Lindblad and corotation torques acting on the planetary embryos.
Corotation torques arise from both entropy and vortensity gradients in the disc, and the possible saturation of these torques is included in the simulations.
The influence of eccentricity and inclination on the migration torques, and of eccentricity and inclination damping are included \citep{cressnels,Fendyke}.

(vi) Type II migration of gap-forming planets is simulated using the impulse approximation of \citet{LinPapaloizou86}, where we use the gap-opening criterion of \citet{Crida} to determine when to switch between type I and II migration.
Thus, when a planet is in the gap-opening regime, the planet exerts tidal torques on the disc to open a gap, and the disc backreacts on to the planet to drive type II migration in a self-consistent manner.

(vii) The accretion of gaseous envelopes on to solid cores occurs once a planet’s mass exceeds 1$\me$. We utilise the formulae based in \citet{Poon21} that are based on fits to gas accretion rates obtained using a 1D envelope structure model \citep{Pap-Terquem-envelopes,PapNelson2005,CPN17}. To calculate these fits \citet{Poon21} performed numerous simulations, embedding planets with initial core masses between 2--15 $\me$ at orbital radii spanning 0.2--50 $\au$, within gas discs of different masses. This allowed for the effects of varying local disc properties to be taken into account when calculating fits to gas accretion rates, a significant improvement on fits used in our previous work \citep[e.g.][]{ColemanNelson14,ColemanNelson16,ColemanNelson16b}. We use these fits until a planet is massive enough to undergo runaway gas accretion and open a gap in the disc. The gas accretion rate is then limited to either the maximum value of the fits from \citet{Poon21}, or the viscous supply rate. All gas that is accreted onto a planet is removed from the surrounding disc, such that the accretion scheme conserves mass.

\subsection{Aerodynamic gas drag}
\label{sec:gasdrag}
Solid bodies embedded within gas discs experience aerodynamic drag, reducing semimajor axes whilst simultaneously damping eccentricities and inclinations.
Stoke's drag is applied to planetesimals/boulders \citep{Adachi} when the size of the body is greater than twice the molecular mean free path ($\lambda$). This switches to Epstein drag  when the mean free path exceeds roughly half the planetesimal size \citep{Weidenschilling_77}.
When the planetesimal size is greater than $\frac{9}{4}\lambda$ we use Stokes' drag law given as:
\begin{equation}
\label{eq:drag_force}
\textbf{F}_{st} = m_{\rm pl} \left(\dfrac{-3 \rho_g C_{D}}{8\rho_{\rm pl}R_{\rm pl}}\right) 
v_{\rm rel}\textbf{v}_{\rm rel}
\end{equation}
Here, $\rho_{\rm g}$ is the local gas density, $\rho_{\rm pl}$ is the internal density of planetesimals, $R_{\rm pl}$ is the planetesimal radius, $v_{\rm rel}$ is the magnitude of the relative velocity between the gas and planetesimals, and $\textbf{v}_{\rm rel}$ is the relative velocity for each vector component. $C_D$ is the dimensionless drag coefficient, taken as a function of the Reynolds number ($R_e$) given below
\begin{equation}
C_D = \left\{ \begin{array}{lll}
24 R_e^{-1} & R_e < 1 \\
24 R_e^{-0.6} & 1 \le R_e < 800 \\
0.44 & R_e > 800
\end{array} \right.
\end{equation}
When the planetesimal size is equal to $9\lambda/4$, both drag regimes are equal, thus we transition to the Epstein drag law given as:
\begin{equation}
\textbf{F}_{ep} = m_{\rm pl} \left(\dfrac{\rho}{\rho_{\rm pl}R_{\rm pl}}\right)\textbf{v}_{\rm rel}c_s
\end{equation}
When the planetesimal size is smaller than $9\lambda/4$ we only use the Epstein drag law.

As mentioned above, circumbinary discs are eccentric, especially around the cavity region. This eccentricity will significantly affect the gas drag forces that act on planetesimals, as the gas velocities and densities will vary at different azimuths around the orbits of the planetesimals. The extent to which the gas velocity and densities deviate from axisymmetry is also dependent on the distance to the central binary, with the strongest deviations occurring close to the central binary, in and around the cavity region.

\begin{figure}
\centering
\includegraphics[scale=0.6]{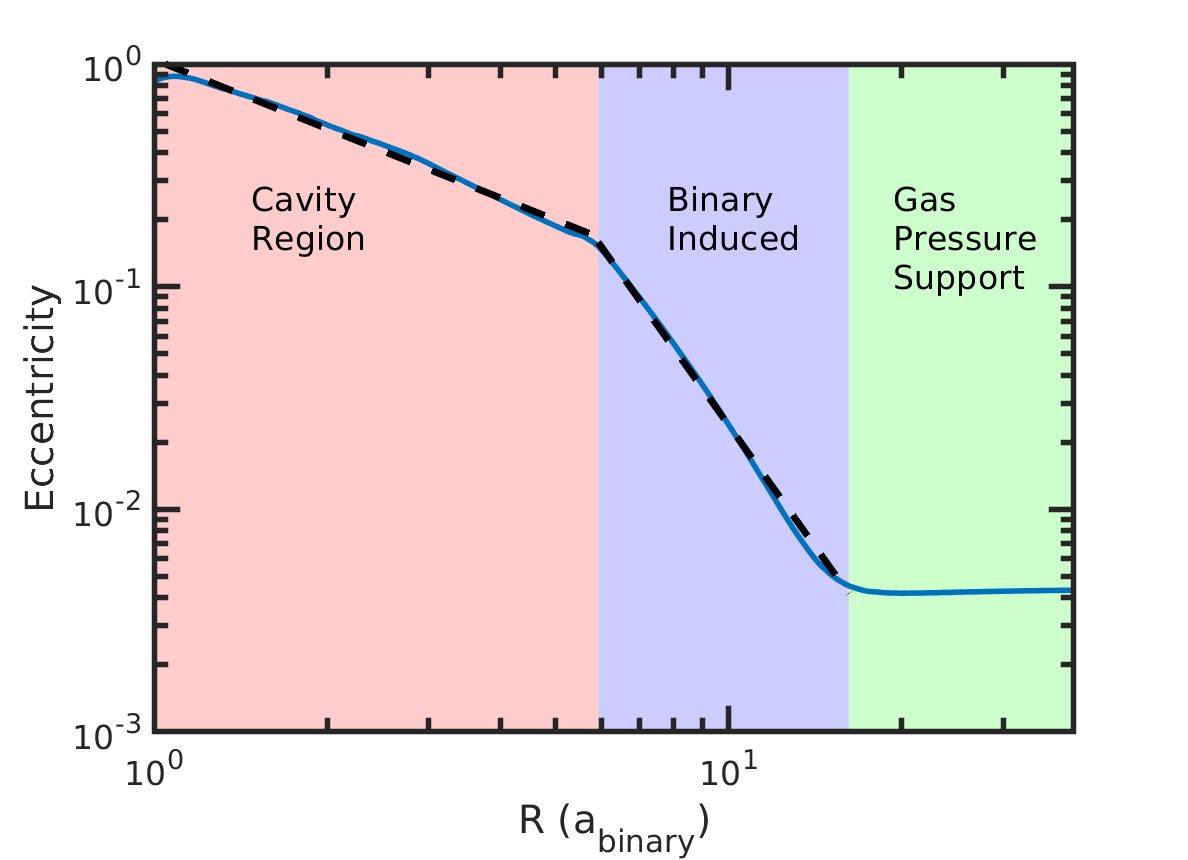}
\caption{Azimuthally averaged eccentricity profile of a circumbinary disc around Kepler-16 (blue line), with coloured patches denoting different regions. The black dashed lines show fits to the eccentricity from equation \ref{eq:ecc_power_k16}.}
\label{fig:ecc_r}
\end{figure}

\subsubsection{Velocity}

\begin{figure*}
\includegraphics[scale=0.55]{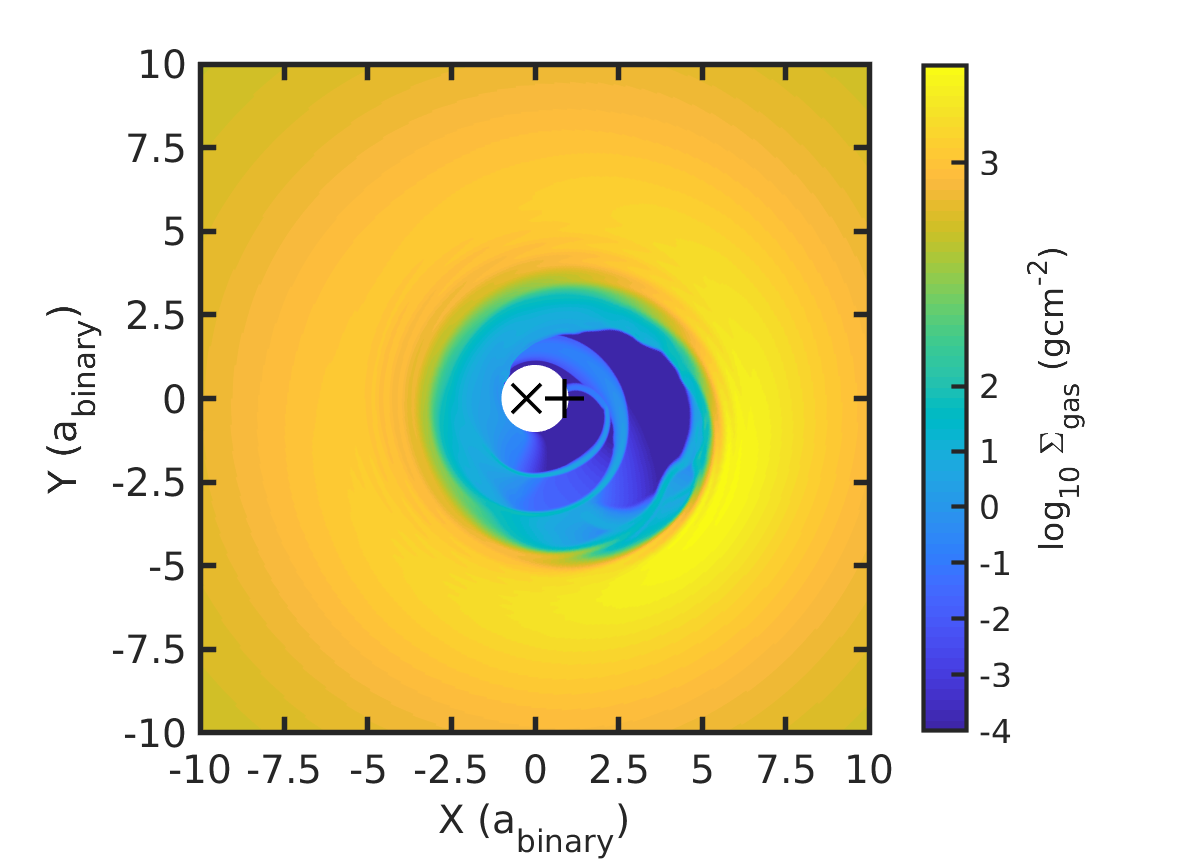}
\includegraphics[scale=0.55]{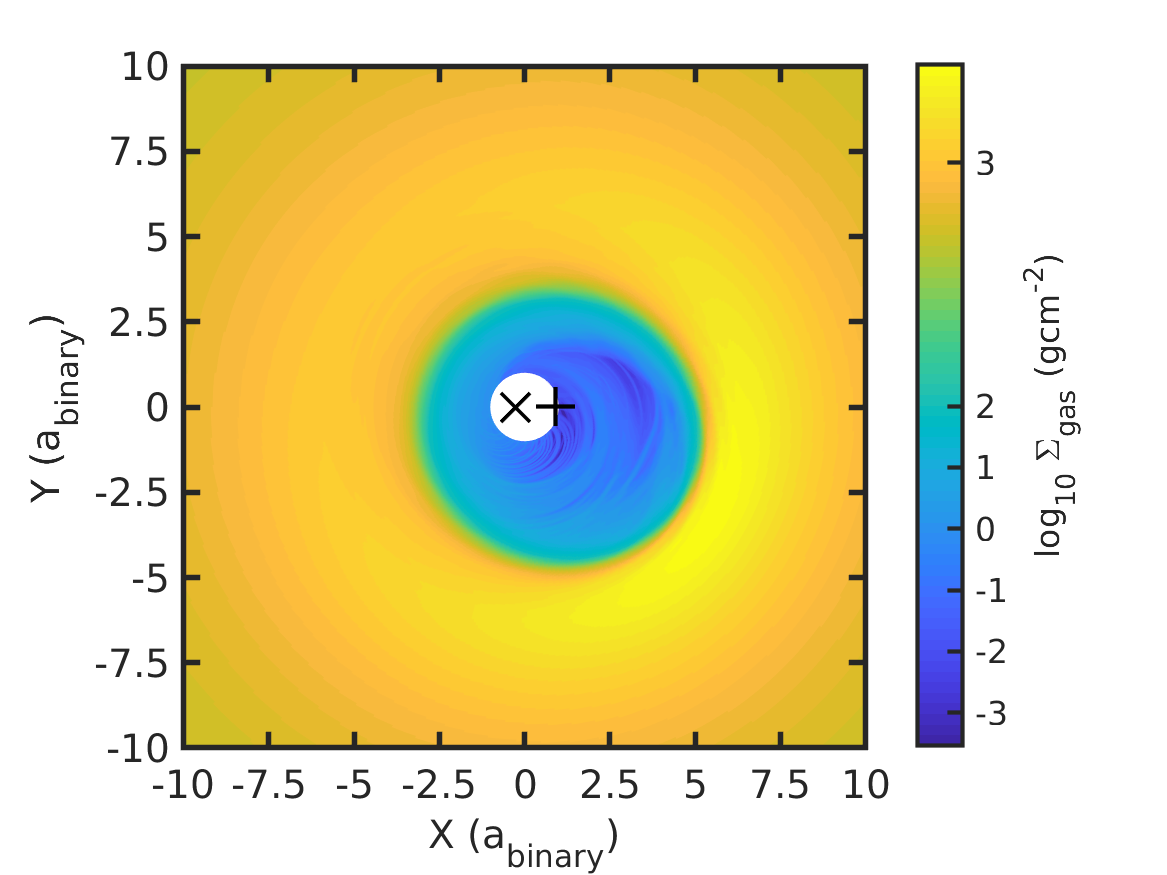}
\caption{2D surface density plots of the gas for a circumbinary disc in the Kepler-16 system. The left-hand panel shows the surface densities from a \textsc{fargo} hydrodynamical simulation after 30,000 binary orbits, whilst the right-hand panel shows time-averaged surface densities over 5000 binary orbits.}
\label{fig:gas_2d}
\end{figure*}

Figure \ref{fig:ecc_r} shows the azimuthally averaged eccentricity profile arising from a 2D {\textsc{fargo}} simulation of the circumbinary disc in the Kepler-16 system (blue line).
As can be seen by the eccentricity profile, and the shaded regions, it can be split into three components.
The eccentricity in the outer region of the disc, $>15 \ab$ is dominated by the pressure support in the disc, $\eta$, and as such remains at a low value.
Since this region of the disc is far from the central binary, the time-varying gravitational potential is barely felt by the gas, i.e. the gas acts as if orbiting a single star, and as such the excitation of the gas orbits is diminished compared to the effects of gas pressure support.
Though the eccentricity seems to be constant here, this is due to the simulation parameters with a constant aspect ratio, and similar surface density profiles in the outer disc region.
In the 1D simulations presented later in this work, the discs will have a varying $\eta$ across the disc, since the temperature and therefore the scale height of the disc are calculated to be in thermal equilibrium.

Moving inwards closer to the star, it is clear that the eccentricity profile can be fit by two power laws (shown by the dashed black lines in fig. \ref{fig:ecc_r}), one extending from central binary out to the vicinity of the cavity apocentre ($5.6 \ab$ for Kepler-16), with another then extending further out towards the outer regions of the disc.
The two power laws correspond to
\begin{equation}
\label{eq:ecc_power_k16}
e(r) =  \left\{ \begin{array}{ll}
\ecav\times 10^{(-0.34959 - 1.0315 \times\log_{10}(r))} ,& r \le 1.1\times\rcavapo \\
\\
\ecav\times 10^{(-0.26591 - 3.622 \times\log_{10}(r))},& r > 1.1\times\rcavapo ,\\ \end{array} \right.
\end{equation}
for Kepler-16, and
\begin{equation}
\label{eq:ecc_power_k34}
e(r) =  \left\{ \begin{array}{ll}
\ecav\times 10^{(-0.38874 - 0.81896 \times\log_{10}(r))} ,& r \le 1.05\times\rcavapo \\
\\
\ecav\times 10^{(-0.32367 - 4.0975 \times\log_{10}(r))},& r > 1.05\times\rcavapo ,\\ \end{array} \right.
\end{equation}
for Kepler-34.
With the masses, orbital separations and eccentricities being different for Kepler-16 and -34, the perturbations induced by the binaries on their respective discs are quantitatively different, which causes different profiles in the disc eccentricities.
This causes the fitting values in eqs. \ref{eq:ecc_power_k16} and \ref{eq:ecc_power_k34} to have different values to accurately fit the disc eccentricity.

With equations \ref{eq:ecc_power_k16} and \ref{eq:ecc_power_k34}, we now have a function for the eccentricity as a function of orbital distance.
This does not however give us a value for the velocity of the gas as a function of azimuth.
Therefore using the equations for eccentricity, we numerically calculate the semi-major axis of gas at a specific azimuth, assuming that the orientation of the orbit is the same as that of the inner disc.
Once the semi-major axis is known, we can therefore then calculate the velocity of the gas, that is then included in the gas drag calculations.
We also account for the gas pressure support of the disc and so we adjust the calculated velocity by
\begin{equation}
    v_{\rm gas} = v_{\rm gas,orb}(1-\eta)
\end{equation}
where $v_{\rm gas,orb}$ is the calculated gas velocity. This velocity is then used in eq. \ref{eq:drag_force} when calculating the relative velocity $v_{\rm rel}$ between the gas and planetesimals, and $\eta$ is the dimensionless measure of the gas pressure support \citep{Nakagawa86}.
\begin{equation}
\eta = -\frac{1}{2}h^2\dfrac{d \ln{P}}{d \ln{r}},
\end{equation}
where $h$ is the local disc aspect ratio.

\subsubsection{Surface density}

Aside from the gas velocity, the other deviation from axisymmetry is the gas density.
This is due to gas piling up at their orbits' apocentres since the orbital velocity there is slower than at pericentre.
The left panel of fig. \ref{fig:gas_2d} shows the gas surface density as a function of $x$ and $y$ from the 2D {\sc{fargo}} simulation for Kepler-16, clearly showing the eccentric cavity, and difference in gas surface density as a function of azimuth for constant orbital distance.
To include this effect in our 1D models, we averaged the gas surface densities as shown in the left panel of fig. \ref{fig:gas_2d} over a period of 5000 binary orbits, once the disc had reached a steady state.
We then apply the averaged surface densities as a constant map onto the 1D disc profile to calculate the gas surface density as a function of orbital distance and azimuth.
The right panel of fig. \ref{fig:gas_2d} shows this map applied to the 1D azimuthally averaged surface density profile of the left panel of fig. \ref{fig:gas_2d}.
As can be seen when comparing the left to the right panel of fig. \ref{fig:gas_2d}, the map applied to a 1D profile provides a good approximation for the eccentric cavity, as well as the changes in gas surface density azimuthally.
Indeed the 2D map applied to the 1D profile approximates the 2D simulations to within $1 \%$ accuracy for the bulk of the disc.
The only region where the map is not as effective at reproducing the 2D results is the streamers within the cavity.
This is due to the averaging of the streamers since their locations change with azimuth depending on the orientation of the cavity with respect to the binary stars.
However since the gas surface density of these streamers is extremely low, typically at least 2 orders of magnitude smaller than the cavity edge, the error in calculating the surface density should be minimal.

Using the 2D map for the surface density, and applying it to our 1D disc model, we can now calculate the gas density that a planetesimal encounters at any location in the disc.
Whilst it may also seem reasonable to apply this value to effects acting on a planet, e.g. migration forces or gas accretion, we choose not to do so.
This is due to the equations detailing those processes having been calculated by averaging over one/many planet orbits, and as such any variations in surface density as a function of the planets azimuthal location in a disc should be already be incorporated.

\begin{table}
\centering
\begin{tabular}{l|ccc}
Parameter & Kepler-16 & Kepler-34 & References\\
\hline
Stellar & & & \\
\hline
$M_{\rm A}\ (\msun)$ & 0.6897 & 1.0479 & $^{1,2}$\\
$M_{\rm B}\ (\msun)$ & 0.2025 & 1.0208 & $^{1,2}$\\
$M_{\rm bin}\ (\msun)$ & 0.8922 & 2.0687 & $^{1,2}$\\
$T_{\rm A}\ ({\rm K})$ & 4000 & 4300 & \\
$T_{\rm B}\ ({\rm K})$ & 3200 & 4300 & \\
$R_{\rm A}\ (\rsun)$ & 2 & 2 & \\
$R_{\rm B}\ (\rsun)$ & 1.5 & 2 & \\
$a_{\rm b}\ (\au)$ & 0.224 & 0.228 & $^{1,2}$\\
$e_{\rm b}$ & 0.15944 & 0.52087 & $^{1,2}$\\
Metallicity (dex) & -0.3 & -0.1& $^{1,3}$\\
\hline
Disc and Cavity & & & \\
\hline
$\acav\ (\ab)$ & 3.8135 & 6.424 & \\
$\ecav$ & 0.4124 & 0.5598 &\\
$\rcavapo\ (\ab)$ & 5.6 & 10 & \\
$C_1$ & 1.2 & 1.05 & \\
$C_2$ & 2.0 & 0.18 & \\
$C_3$ & 0.08 & 0.045 & \\
$\alpha_{\rm b}$ & $2\times 10^{-3}$ & $2\times 10^{-3}$ &\\
R$_{\rm in}\ (\au)$ & 0.224 & 0.228 & \\
R$_{\rm out}\ (\au)$ & 100 & 100 & \\
$f_{\rm UV}$ & $10^{42}\rm s^{-1}$ & $10^{42}\rm s^{-1}$ & \\
$r_{\rm g} (\au)$ & 7.66 & 17.76 & \\
$\dot{M}_{\rm pe,ext}\ (M_{\odot}/{\rm yr})$& $3\times 10^{-8}$ & $3\times 10^{-8}$ \\
\end{tabular}
\caption{System and disc parameters. References: $^1$ \citet{Doyle11,Triaud22}, $^2$ \citet{Welsh12}, $^3$ \citet{Everett13}.}
\label{tab:sim_param}
\end{table}

\begin{table*}
\centering
\begin{tabular}{l|ccccccc}
Star & $ M_{\rm disc} (M_{\rm bin})$ & $\Sigma_{\rm g,0} (\rm gcm^{-2})$ & Metallicity (Solar) & $m_{\rm pl} (\me)$ & $m_{\rm pltml} (\me)$ & $M_{\rm total} (\me)$ & $N_{\rm pltml}$\\
\hline
Kepler 16 & 0.05 & 632.4 & 0.5 & 0.1 & 0.01 & 18.44 & 1484\\
Kepler 16 & 0.075 & 948.6 & 0.5 & 0.1 & 0.01 & 27.46 & 2386\\
Kepler 16 & 0.1 & 1264.9 & 0.5 & 0.1 & 0.01 & 36.32 & 3272\\
Kepler 16 & 0.125 & 1581.1 & 0.5 & 0.1 & 0.01 & 45.0 & 4140\\
Kepler 16 & 0.15 & 1897.3 & 0.5 & 0.1 & 0.01 & 53.59 & 4999\\
Kepler 16 & 0.175 & 2213.5 & 0.5 & 0.1 & 0.01 & 62.09 & 5849\\
Kepler 16 & 0.2 & 2529.7 & 0.5 & 0.1 & 0.01 & 70.51 & 6691\\

Kepler 16 & 0.05 & 632.4 & 1 & 0.2 & 0.02 & 36.72 & 1546\\
Kepler 16 & 0.075 & 948.6 & 1 & 0.2 & 0.02 & 54.42 & 2431\\
Kepler 16 & 0.1 & 1264.9 & 1 & 0.2 & 0.02 & 71.7 & 3295\\
Kepler 16 & 0.125 & 1581.1 & 1 & 0.2 & 0.02 & 88.72 & 4146\\
Kepler 16 & 0.15 & 1897.3 & 1 & 0.2 & 0.02 & 105.52 & 4986\\
Kepler 16 & 0.175 & 2213.5 & 1 & 0.2 & 0.02 & 122.08 & 5814\\
Kepler 16 & 0.2 & 2529.7 & 1 & 0.2 & 0.02 & 138.5 & 6635\\

Kepler 16 & 0.05 & 632.4 & 2 & 0.4 & 0.04 & 72.84 & 1591\\
Kepler 16 & 0.075 & 948.6 & 2 & 0.4 & 0.04 & 107.36 & 2454\\
Kepler 16 & 0.1 & 1264.9 & 2 & 0.4 & 0.04 & 141.2 & 3300\\
Kepler 16 & 0.125 & 1581.1 & 2 & 0.4 & 0.04 & 174.4 & 4130\\
Kepler 16 & 0.15 & 1897.3 & 2 & 0.4 & 0.04 & 207.12 & 4948\\
Kepler 16 & 0.175 & 2213.5 & 2 & 0.4 & 0.04 & 239.16 & 5749\\
Kepler 16 & 0.2 & 2529.7 & 2 & 0.4 & 0.04 & 270.84 & 6541\\
\hline
Kepler 34 & 0.05 & 1466.4 & 0.5 & 0.15 & 0.015 & 41.79 & 2366\\
Kepler 34 & 0.075 & 2199.6 & 0.5 & 0.15 & 0.015 & 61.365 & 3671\\
Kepler 34 & 0.1 & 2932.9 & 0.5 & 0.15 & 0.015 & 80.445 & 4943\\

Kepler 34 & 0.05 & 1466.4 & 0.75 & 0.225 & 0.0225 & 62.1 & 2390\\
Kepler 34 & 0.075 & 2199.6 & 0.75 & 0.225 & 0.0225 & 91.0575 & 3677\\
Kepler 34 & 0.1 & 2932.9 & 0.75 & 0.225 & 0.0225 & 119.115 & 4924\\

Kepler 34 & 0.05 & 1466.4 & 1 & 0.3 & 0.03 & 82.2 & 2410\\
Kepler 34 & 0.075 & 2199.6 & 1 & 0.3 & 0.03 & 120.3 & 3680\\
Kepler 34 & 0.1 & 2932.9 & 1 & 0.3 & 0.03 & 157.23 & 4911\\

\end{tabular}
\caption{Simulation parameters for Kepler-16 and Kepler-34}
\label{tab:initial}
\end{table*}

\subsection{Simulation Parameters}

For both Kepler-16 and Kepler-34, we initialise the gas surface density profile of the circumbinary discs using
\begin{equation}
\Sigma_{\rm g}(r)=\Sigma_{\rm g,0}(r/ \au)^{-\alpha_{\Sigma}}
\end{equation}
where $\Sigma_{\rm g,0}$ is the initial surface density at 1$\au$ and $\alpha_{\Sigma}$ is the slope of the surface density. The initial planetesimal surface density is then initialised by multiplying the gas surface density by the disc metallicity, $Z$ where we define the metallicity relative to solar as being equivalent to the solids-to-gas ratio introduced by \citet{Hayashi}. We smoothly increase the mass of solids exterior to the water ice line by a factor of 2 by increasing the numbers of planetesimals. The factor of 2 increase in solids is consistent with the increase in water content obtained by \citet{Lodders2003} for Solar System objects. From the total metallicity of each system, we assume that planetesimals and embryos contain half of the total metallicity, with the remaining half being locked in small dust that contributes to calculating the opacity of the circumbinary discs.

Similar to the simulations presented in \citetalias{Coleman23} we vary the initial mass and metallicity of the circumbinary discs. For the initial disc mass we explore values between 0.05--0.2$\times M_{\rm bin}$ for Kepler-16 and between 0.05--0.1$\times M_{\rm bin}$ for Kepler-34. The difference in the initial disc masses relative to the combined stellar mass is due to Kepler-34 being more massive than Kepler-16, and so is unable to contain a sufficiently massive disc relative to the stellar mass, since the disc would be gravitationally unstable \citep{Haworth20}. For the metallicity, we explore values of 0.5, 1, and 2 times Solar for Kepler-16, and 0.5, 0.75 and 1 times Solar for Kepler-34. For Kepler-16 we take the stellar parameters from \citet{Doyle11}, whilst for Kepler-34 we take them from \citet{Welsh12}. A full list of our stellar and disc parameters, including those appropriate for the additions to account for the non-axisymmetric nature of the circumbinary, can be found in Table \ref{tab:sim_param}.

We initialise our simulations with between 23 to 36 planets for Kepler-16 and 33 to 42 for Kepler-34. In each disc, the planets were placed with equidistant spacing in the interval 2.25--20$\au$, whilst the planetesimals are placed between 2--25$\au$. We then include between 1484--6541 planetesimals depending on the metallicity of the disc. We set the initial planet mass to be between 0.1--0.4$\me$ for Kepler-16 and 0.15--0.6$\me$ for Kepler-34. For the planetesimals we assume that each planetesimal represents a group of planetesimals with a combined mass equal to 1/10th of that for the planets. We choose these combinations of masses and total numbers of initial planets and planetesimals to allow for reasonable computational runtimes.\footnote{Typically, simulations took between 2-12 months to complete depending on the planetesimal size.} The numbers differ significantly from Kepler-16 to Kepler-34 since the total mass of Kepler-34 is over twice that of Kepler-16, and so to maintain similar initial numbers of planetesimals, they require larger initial masses. The effective physical radii of planetesimals were set to 10 m, 100 m, 1 km or 10 km. We set the planet and planetesimal densities to either 1.5 or 3 g cm$^{-3}$ depending on whether they form outside or inside the iceline, respectively. Their eccentricities and inclinations were initialized randomly between 0–-0.02 and 0-–$0.36^o$, respectively. These eccentricities and inclinations will evolve over time due to interactions with planetary embryos, and through gas drag with the local gas disc. For each combination of parameters, we run 5 realizations for Kepler-16 and 10 realizations for Kepler-34, where we use a different random number seed to generate the initial planet and planetesimal positions and velocities. Table \ref{tab:initial} outlines the combinations for our simulation parameters.

\section{General simulation features}
\label{sec:general}
Before we discuss the resulting planetary systems that form in each individual system, we will outline similar processes that occur throughout the simulations.
These processes are found to be qualitatively similar in both the Kepler-16 and -34 simulations, but may occur at slightly different locations of the disc, or at different efficiencies, due to the parameters of the central binary system, i.e. mass ratio and binary eccentricity.
In regards to the evolution of the circumbinary discs, they evolve in similar manners to that described in Sect. 4.1 of \citetalias{Coleman23}, where external photoevaporation acts to the truncate the outer disc, whilst gas was removed from the inner disc by accreting on to the central stars. In the innermost regions of the disc, tidal torques from the binary stars act to carve a central cavity that persists for the entirety of the disc lifetime. With the evolution of the circumbinary discs simulated here being similar to those presented in \citetalias{Coleman23}, the migration tendencies of the planets were also analogous to that described in Sect. 4.2 of \citetalias{Coleman23}, where planets would typically migrate inwards before becoming trapped at the outer edge of the central cavity. The one main difference between the circumbinary discs presented in this work an that in \citetalias{Coleman23} is that here the mass budget of solids was locked into planetesimals rather than in pebbles. Whilst both pebbles and planetesimals experience gas drag, they do so at varying levels of effectiveness. We now discuss how the planetesimals evolve in the circumbinary discs depending on their size.

\begin{figure}
\includegraphics[scale=0.6]{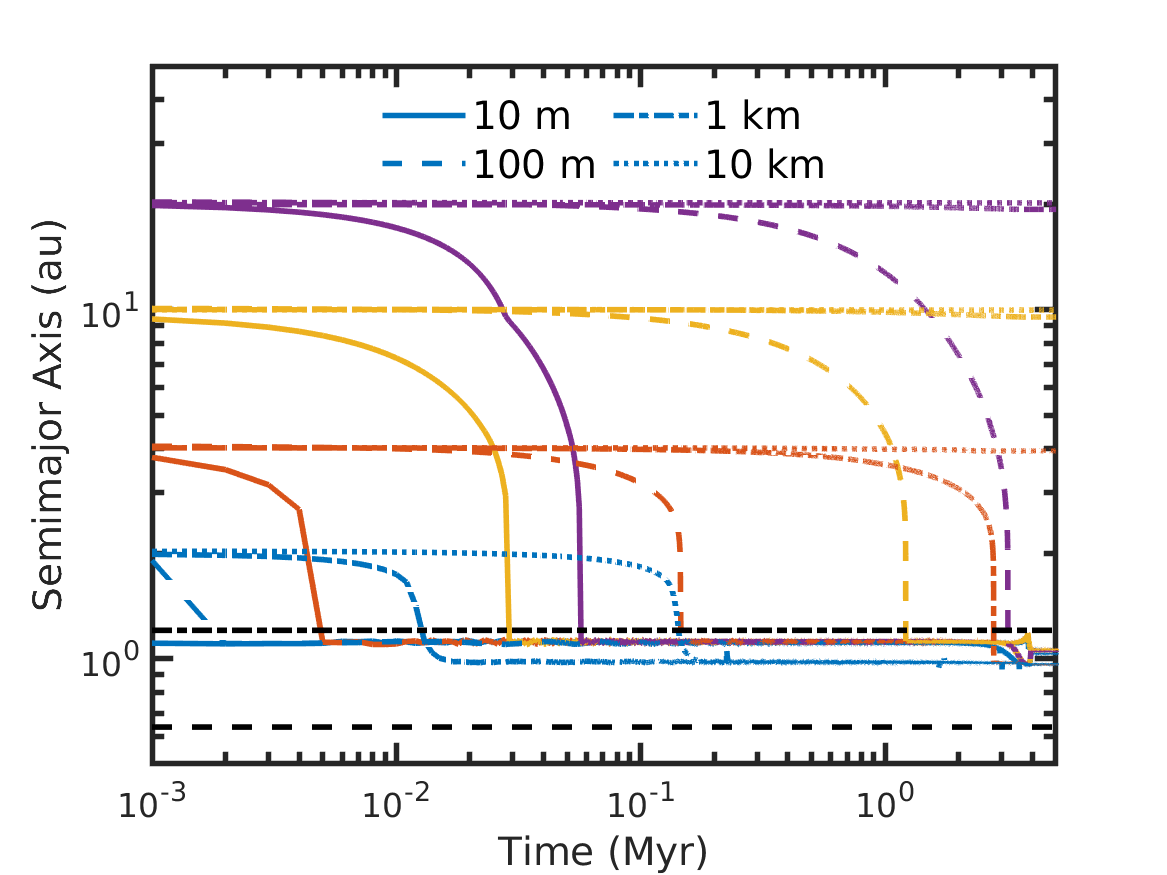}
\caption{Semimajor axis evolution of planetesimals in fiducial disc around Kepler-16. The different line styles denote different planetesimal sizes explored: 10m (solid), 100m (dashed), 1km (dot-dashed) and 10km (dotted). The horizontal dashed black line denotes the outer edge of the zone of dynamical instability, whilst the horizontal dot-dashed black line represents the apocentre of the central cavity. The different coloured lines represent the starting planetesimal locations: 2$\au$ (blue), 4$\au$ (red), 10$\au$ (yellow), and 20$\au$ (purple).}
\label{fig:pltml_sma}
\end{figure}

\begin{figure}
\includegraphics[scale=0.6]{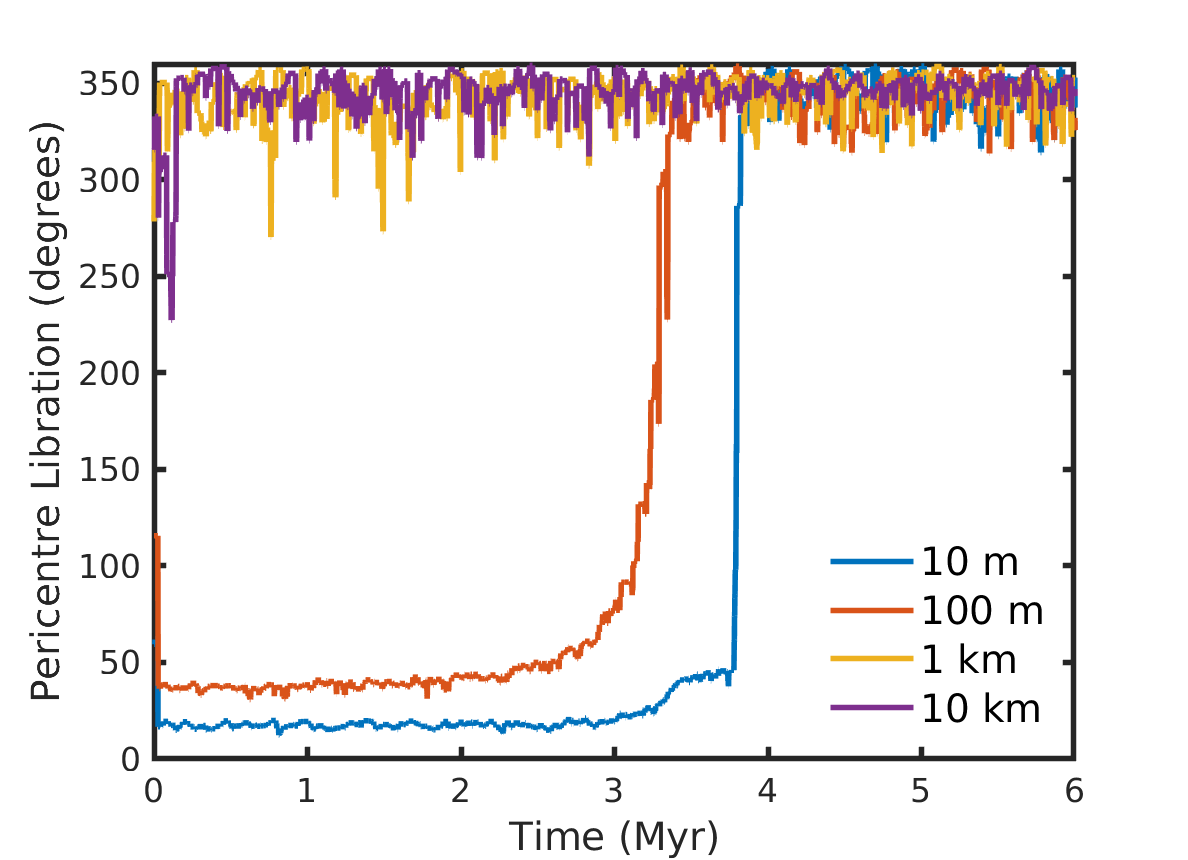}
\caption{Libration of the planetesimal pericentres aligned to the apocentre of the cavity region in the circumbinary discs. Different colours denote different planetesimal sizes explored: 10m (blue), 100m (red), 1km (yellow) and 10km (purple).}
\label{fig:pltml_peri}
\end{figure}

\subsection{Concentration of small solids}
As discussed in Sect. \ref{sec:gasdrag}, solid bodies experience aerodynamic drag when they are embedded in gaseous discs. The effectiveness of the gas drag depends on the size of the solid bodies, with smaller planetesimals experiencing large amounts of drag compared to larger planetesimals \citep{Adachi,Weidenschilling_77}. With our simulations including bodies with radii between 10m to 10km, there will be a large difference in the evolution of the planetesimals. To initially test their evolution, we place planetesimals of different sizes in a circumbinary disc around Kepler-16 with an initial disc mass of 10\% of the combined mass of the stars in Kepler-16. We place the planetesimals between 2-30$\au$ and allow them to start to drift after the discs have evolved for 50,000 years. This is to allow the discs to reach a quasi-steady state.

In Fig. \ref{fig:pltml_sma} we show the semimajor axis evolution for a selection of planetesimals with initial semimajor axes equal to 2 $\au$ (blue), 4 $\au$ (red), 10 $\au$ (yellow), and 20 $\au$ (purple). Planetesimals of different sizes are shown by different line styles. The horizontal black dashed line denotes the outer edge of the zone of dynamical instability \citep{Holman99}, whilst the black dot-dashed line shows the location of the cavity apocentre. Firstly, looking at the 10 m planetesimals, denoted by the solid lines, it is clear that they all quickly drift inwards towards the central cavity within the first 0.1 Myr of the disc lifetime. This creates a significant planetesimal belt around the cavity, similar to that seen in pervious works \citep{Marzari08}. Once near the central cavity, they become trapped at the apocentre of the cavity as it as a natural pressure bump, nullifying inward gas drag. With the cavity being eccentric, the planetesimals then align the pericentres of their orbits with the cavity apocentre as it precesses, as they experience varying levels of gas drag around their orbit due to the non-axisymmetric nature of the gas. This is consistent with that observed in previous works \citep{Scholl07}. The planetesimals remain aligned with the disc until the disc has been fully dispersed after 3.9 Myr, where they then precessed away from their alignment, though remaining on stable orbits as they were sufficiently clear of the region of dynamical instability. This alignment is shown by the blue line in Fig. \ref{fig:pltml_peri}, were we present the temporal evolution of the libration of difference in pericentres between planetesimals and the cavity apocentre. Those planetesimals with small librations have their pericentres well aligned with the cavity apocentre, whilst those with large librations are not aligned with their pericentres precessing at different rates to the disc. The initial alignment for the 10m planetesimals is clear, as well as the escape from alignment when the disc nears the end of its lifetime at around 3.8 Myr.

Increasing in size to 100m planetesimals, shown by the dashed lines in Fig. \ref{fig:pltml_sma}, it is clear that there is sufficient gas drag to allow all of the planetesimals to drift into the cavity region from at least 20$\au$, consistent with that observed around single stars \citep{ColemanNelson16}. Like 10m planetesimals, the 100m planetesimals also remained near the cavity once they arrived, and again aligned their pericentres with the cavity apocentre. However, as the 100m planetesimals are larger, they experience weaker drag forces than 10m planetesimals. This allows the planetesimals to be more weakly aligned with the cavity apocentre as shown by the red line in Fig. \ref{fig:pltml_peri}. Additionally, as time progresses and the disc reduces in mass, then the gas drag forces are equally reduced, which allows the planetesimals to move further out of alignment with the cavity apocentre. By the end of the disc lifetime after 3.9 Myr, the 100m planetesimals were already unaligned with the cavity, and orbiting freely. Indeed, the red line in Fig. \ref{fig:pltml_peri} has the planetesimals becoming unaligned after $\sim 3.2$ Myr.

Looking at larger planetesimals, those of 1 or 10 km, it is well established that objects of these sizes experience limited gas drag forces \citep{Adachi,Weidenschilling_77}. This typically results in those objects not being able to drift far from their initial positions. Indeed, from the dot-dashed and dotted lines in Fig. \ref{fig:pltml_sma}, showing the semimajor axis evolution for 1 and 10 km planetesimals respectively, it is clear that only planetesimals initially close to the cavity were able to drift to the outer edge of the cavity. For 1 km, planetesimals, those with initial semimajor axes less than $5\au$ were able to reach the cavity, whilst for 10 km, only those with semimajor axes less than 2.5$\au$ were able to reach the cavity, since they were initially situated nearby. However, unlike the smaller planetesimals that were able to align their orbits with the cavity, 1 and 10 km planetesimals did not experience enough gas drag in order to align their orbits. This is shown by the yellow and purple lines in Fig. \ref{fig:pltml_peri} where the large libration of $\sim350^{\circ}$ in relation to the cavity apocentre indicates they are not aligned. For those planetesimals further out in the disc, Fig. \ref{fig:pltml_sma} shows they were only able to move a small distance away from their initial locations.

\begin{figure}
\includegraphics[scale=0.6]{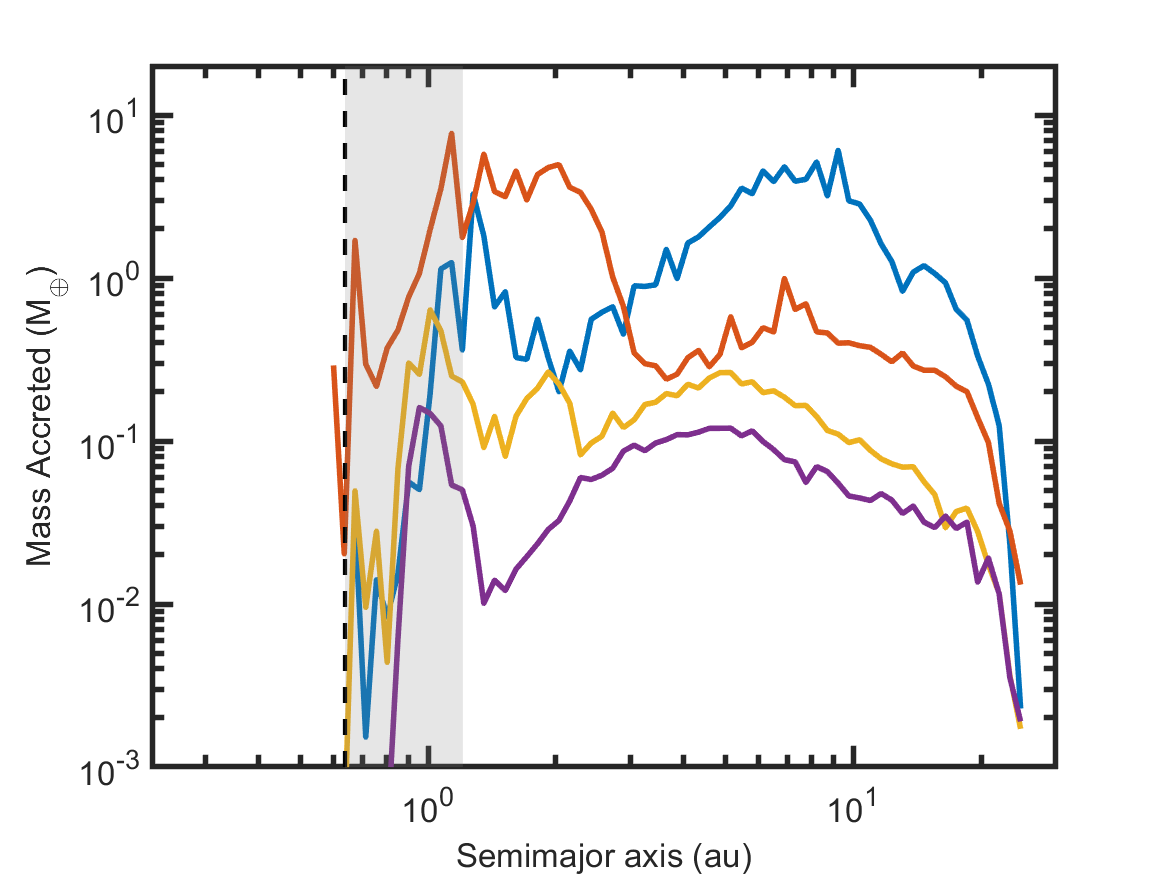}
\caption{Profiles showing the average radial distribution of planetesimal mass accreted by planets throughout the Kepler-16 circumbinary disc. The black dashed line denotes the dynamical stability limit \citep{Holman99}, with the grey shaded region representing the region out to the cavity apocentre. The different colours represent the averaged profiles from simulations with different planetesimal sizes: 10m  (blue), 100m (red), 1km (yellow), and 10km (purple).}
\label{fig:accretion_sites_k16}
\end{figure}

\begin{figure}
\includegraphics[scale=0.6]{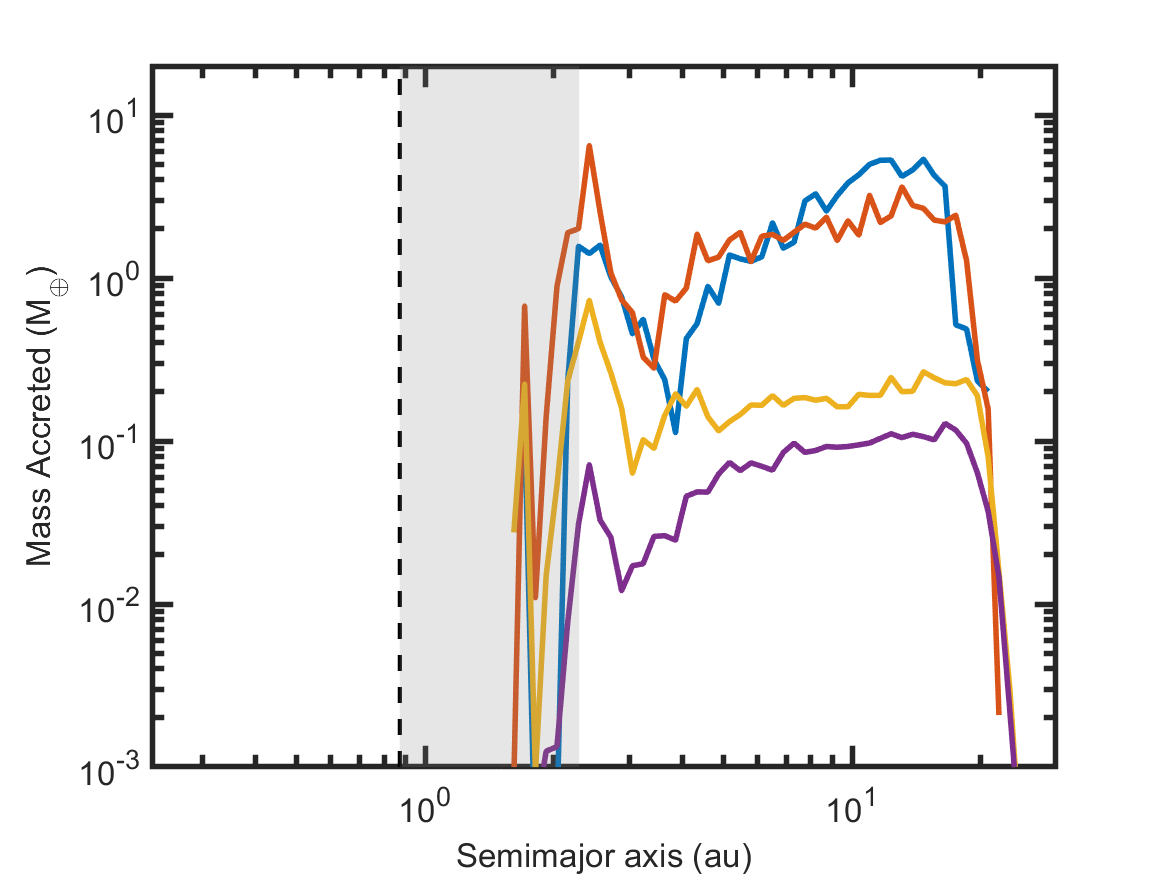}
\caption{Same as Fig. \ref{fig:accretion_sites_k16} but for the Kepler-34 simulations.}
\label{fig:accretion_sites_k34}
\end{figure}

\subsection{Sites of Accretion}
\label{sec:sites}
When looking at the locations that planets are able to accrete planetesimals, we find there are specific sites of accretion, i.e. regions of the disc where significant planetesimal accretion occurs.
In previous simulations around single stars, the main sites of accretion would be found around the water ice line.
This enhancement in accretion would be due to a local enhancement of planetesimals through the inclusion of water ice in their composition, but also through this region acting as a zero migration zone for growing planets, stalling their migration through the disc.
Around the binary systems considered here, the water ice line is located around the cavity regions and so its effects are also coupled with that of the cavity acting as a migration trap both for planets and planetesimals, the latter seen in Fig. \ref{fig:pltml_sma} especially for 10m and 100m planetesimals from across the disc. This allows that region to be an effective location for planetesimals accretion.

In Fig. \ref{fig:accretion_sites_k16} we show where mass is accreted in the disc for simulations with different planetesimal sizes including 10m (blue), 100m (red), 1km (yellow), and 10km (purple). All values are taken as averages across all of the simulations for those specific planetesimal sizes. The vertical dashed lines represent the dynamical stability limit, whilst the grey shaded region represents the region out to the cavity apocentre. Looking at the blue line in Fig. \ref{fig:accretion_sites_k16} it is clear that there are two mains sites of accretion. The first being around the apocentre of the cavity where those planetesimals were able to drift through the disc and then become trapped around the central cavity. Then, once planets migrated to that region, they were able to attain larger accretion rates than initially expected, due to the increase number of planetesimals in the region. In addition to the accretion site around the cavity, 10m planetesimals were also accreted en masse at distances 4--10$\au$. This was due to those planetesimals having small eccentricities, due to the enhanced gas drag that they feel, which allowed planets to accrete them efficiently since the relative velocities between the planets and planetesimals were negligible. This is consistent to what was also found for small planetesimals in simulations around single stars \citep{ColemanNelson16}, unsurprising since in the circumbinary discs here, those regions are far from the central binary, rendering their effects on the evolution of the planetesimals insignificant.

Moving to larger 100m planetesimals, it is clear by the red line in Fig. \ref{fig:accretion_sites_k16} that these planetesimals are mainly accreted around the cavity and the location of the water iceline, up to $\sim 3\au$. These are regions where planets often become trapped due to net-zero torques acting on them, and planetesimals congregate due to pressure bumps formed by the central cavity. Interestingly, these planetesimals, though less mobile, were accreted in larger numbers around the cavity region than their smaller 10m counterparts. This was due to larger numbers of 100m planetesimals reaching the cavity region, since they were not accreted further out in the disc, unlike the 10m planetesimals. This reduction in the accretion rates in the outer region was due to the reduction in gas drag forces for the larger planetesimals, which reduced their mobility (though not enough to stop them reaching the cavity). Additionally, the reduction in mobility for these planetesimals allows them to become trapped in resonances with migrating planets. This allows these shepherded rings to move through the disc slowly with the planets, until the planets reach the zero migration zones around the water ice line, similar to that also observed to occur around single stars \citep{ColemanNelson16}. Then, as the spacings between planets and planetesimals compresses, the resonances break allowing planets to quickly accrete the once shepherded planetesimals, significantly increasing their mass. This accounts for the increase in planetesimal mass accreted outside of the cavity in Fig. \ref{fig:accretion_sites_k16} and out to $\sim 3\au$. 

Whilst the smaller 10m and 100m planetesimals were actively mobile, in that they could migrate to the cavity region before the end of the disc lifetime, larger 1km and 10km sized planetesimals are not able to migrate as far in the disc, as was shown in Fig. \ref{fig:pltml_sma}. This lack of mobility results in the reduced accretion rates, and their effectiveness at being accreted across the entire circumbinary disc, as shown by the yellow and purple lines in Fig. \ref{fig:accretion_sites_k16}. However, whilst those planetesimals are generally immobile, those that were initially located near the cavity were able to drift there and be accreted by planets that then migrated there. Additionally, as planets migrated through the disc, they can also shepherd 1 km sized planetesimals with them as the planetesimals enter into resonance with the planets \citep{ColemanNelson16}. This then aids the accretion of those planetesimals once migration ceases at the cavity edge, though this was less effective for these more massive planetesimals than those 100m sized.

With Fig. \ref{fig:accretion_sites_k16} showing the accretion sites for discs around Kepler-16, we now look at whether there are similar sites of accretion around Kepler-34. Figure \ref{fig:accretion_sites_k34} shows the sites of accretion for discs around Kepler-34, with the line colours denoting the different planetesimal sizes, the same as those in Fig. \ref{fig:accretion_sites_k16} for Kepler-16. Similar to Kepler-16, the outer cavity edge is seen to be an effective accretion site as planetesimals and planets congregate there after drifting and migrating through the disc. This is seen for planetesimals of all sizes, though is most effective for 100m planetesimals, similar to Kepler-16.

Looking further out in the discs around Kepler-34, we again see that 10m planetesimals are accreted very efficiently between 5--15$\au$, similar to those around Kepler-16. However, for 100m planetesimals around Kepler-34, they are also accreted efficiently further out in the disc, away from the cavity. This is due to the planetesimals experiencing larger gas drag forces around the more massive central binary for equivalent eccentricities, as a result of larger relative velocities, and gas densities. The increased gas drag allows the planetesimals to circularise at a faster rate, reducing their relative velocities to planets, that allows for more efficient accretion similar to that found for 10m planetesimals. Whilst the accretion rates of 100m planetesimals was increased compared to Kepler-16, the simulations with 1km and 10km planetesimals observed similar behaviour for both Kepler-16 and Kepler-34 where accretion rates were reduced by the large relative velocities between planets and planetesimals.

\section{Overall Outcomes of the Simulations}
\label{sec:results}

With the section above outlining the general behaviour of the planetesimals and determining the main accretion sites for planets, we now present the overall results of our simulations around both Kepler-16 and Kepler-34. Since formation and evolution processes are similar within both systems, we combine our discussion for both systems here, whilst we will also compare our results to previous results for these systems that arose from the pebble accretion scenario \citepalias{Coleman23}. Initially we will discuss the formation of systems similar to Kepler-16 and Kepler-34, before analysing the planet populations formed within the simulations as a whole.

\subsection{Formation of example systems}
\label{sec:examples}

\begin{figure}
\includegraphics[scale=0.6]{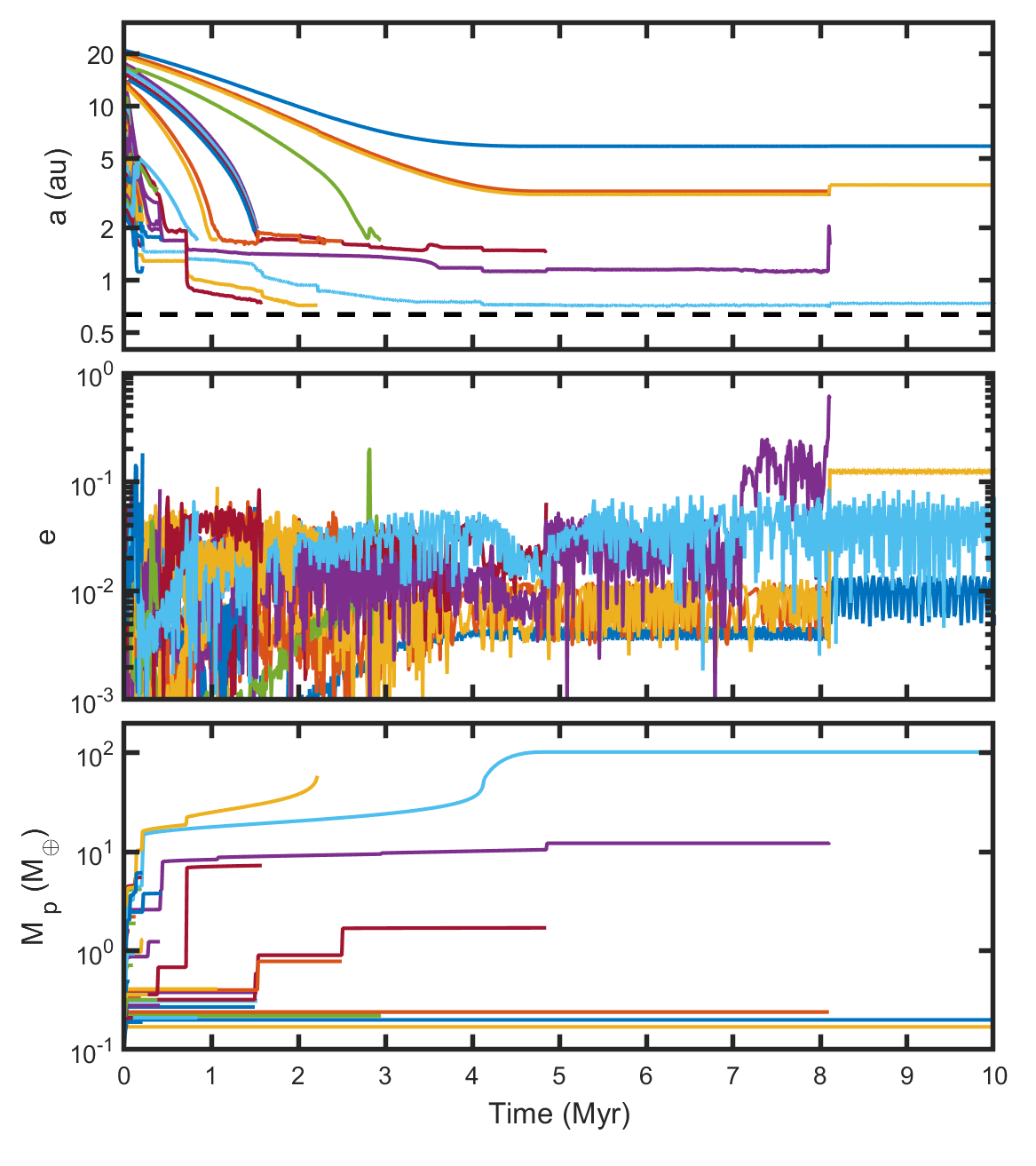}
\caption{Temporal evolution of planet semimajor axes (top), eccentricities (middle), and masses (bottom) for an example simulation around Kepler-16. The planetesimal size for this simulation was set to 10m. The dashed horizontal black line denotes the outer edge of the zone of dynamical instability.}
\label{fig:sim_k16_10m_multi}
\end{figure}

\begin{figure}
\includegraphics[scale=0.6]{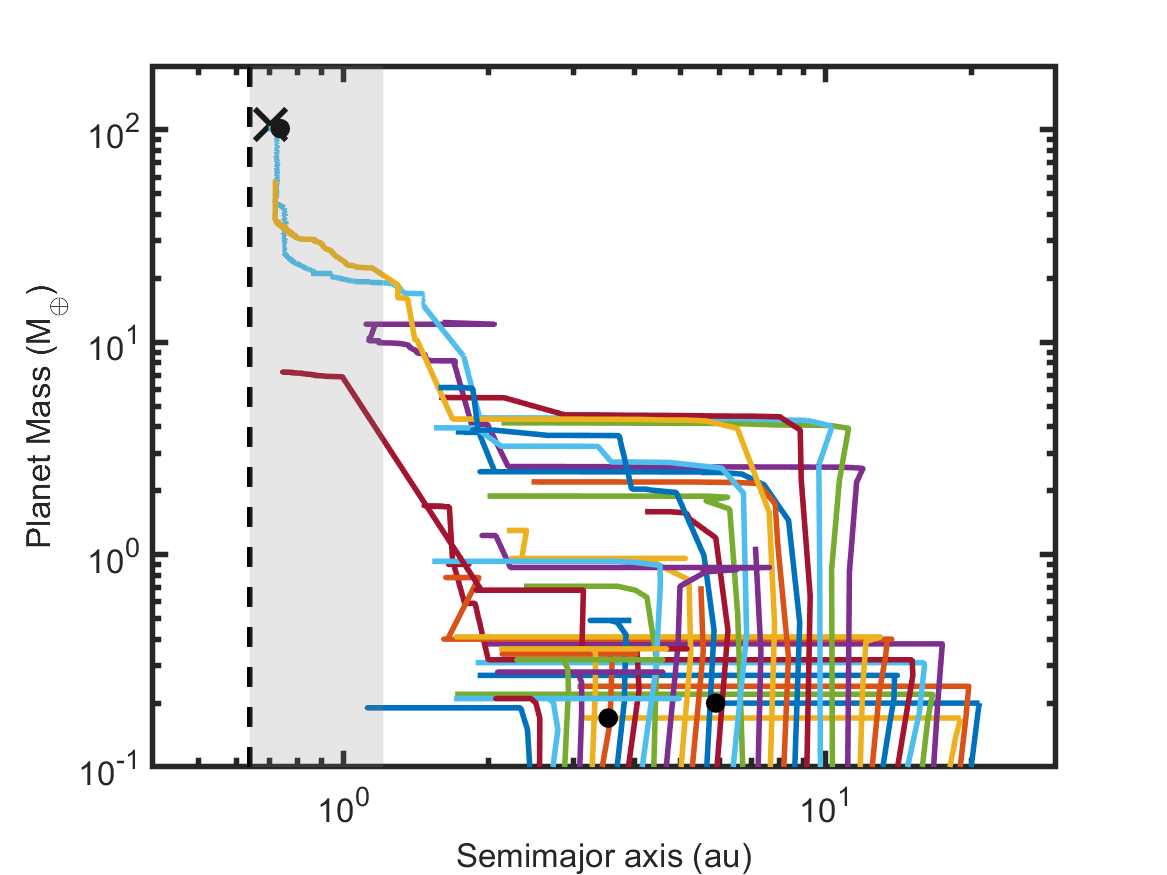}
\caption{Evolution of planet mass versus semimajor axis for the simulation shown in Fig. \ref{fig:sim_k16_10m_multi}. Filled black circles represent final masses and semimajor axes for surviving planets. The black cross shows the mass and semimajor axis of Kepler-16b. The dashed black line denotes the outer edge of the zone of dynamical instability, whilst the grey shaded region represents the cavity region out to the cavity apocentre.}
\label{fig:sim_k16_10m_mva}
\end{figure}

\subsubsection{Kepler-16b}
Beginning with Kepler-16, Fig. \ref{fig:sim_k16_10m_multi} shows the temporal evolution of planet semimajor axes (top panel), eccentricities (middle panel), and masses (bottom panel) of a simulation that formed a planet and system similar to Kepler-16b. Figure \ref{fig:sim_k16_10m_mva} shows the mass versus semimajor axis evolution of the forming planets, where the black points represent the final planet masses and semimajor axes. The dashed black line in Figs. \ref{fig:sim_k16_10m_multi} and \ref{fig:sim_k16_10m_mva} shows the outer edge of the zone of dynamical instability for Kepler-16 \citep{Holman99}, while the black cross represents Kepler-16b \citep{Doyle11,Triaud22}. The grey shaded region in Fig. \ref{fig:sim_k16_10m_mva} represents the cavity region
out to the cavity apocentre. The planetesimal size for the simulation was set to 10m, the initial disc mass was equal to 15 per cent of the combined stellar mass, and the metallicity was equal to 0.5 $\times$ Solar metallicity.

As can be seen in the bottom panel of Fig. \ref{fig:sim_k16_10m_multi}, planetary growth occurs extremely quickly, with many planets rising in mass from their initial 0.1$\me$ up to $\sim$few$\me$ within the first 0.2 Myr. This rapid accretion was due to the small planetesimal sizes allowing efficient growth for planets initially located out to 10$\au$. Once those planets reached super-Earth masses, they quickly migrated towards the central stars, becoming trapped at the outer edge of the cavity region where the water iceline also acts as a migration trap \citepalias[See Fig. 6 of ][ for a migration map for Kepler-16]{Coleman23}.

With multiple planets growing and migrating to the cavity region, this allowed for numerous and frequent interactions, that caused some planets to be ejected from the system after begin forced to interact with one of the central stars, whilst other planets were lost through mutual collisions. These collisions allowed some planets to grow further to reach masses $\sim15\me$. For two of these planets, they continued to accrete planetesimals that drifted to the cavity region, before then being able to undergo runaway gas accretion. The first planet to do this, as shown by the yellow line in Figs. \ref{fig:sim_k16_10m_multi} and \ref{fig:sim_k16_10m_mva}, underwent runaway gas accretion after 2.1 Myr. As the planet was already orbiting at the cavity location, further interactions with planets on exterior orbits forced it to increase its eccentricity where it then interacted with the central binary stars and was ejected from the system. The second planet to undergo runaway gas accretion did so after 4.1 Myr, shown by the light blue line, reaching a mass similar to that of Kepler-16b. Since this occurred near the end of the disc lifetime, and with there being few planets to interact with, the planet maintained its orbit near the central cavity. Once the disc dispersed after 4.8 Myr, interactions between less massive planets orbiting slightly further from the cavity increased due to a reduction in damping from the local gas disc. This caused two of those planets to collide, further increasing the mass of the super-Earth mass planet, before it then interacted with the orbiting giant planet after 8.1 Myr, resulting in its ejection from the system.

\begin{figure}
\includegraphics[scale=0.6]{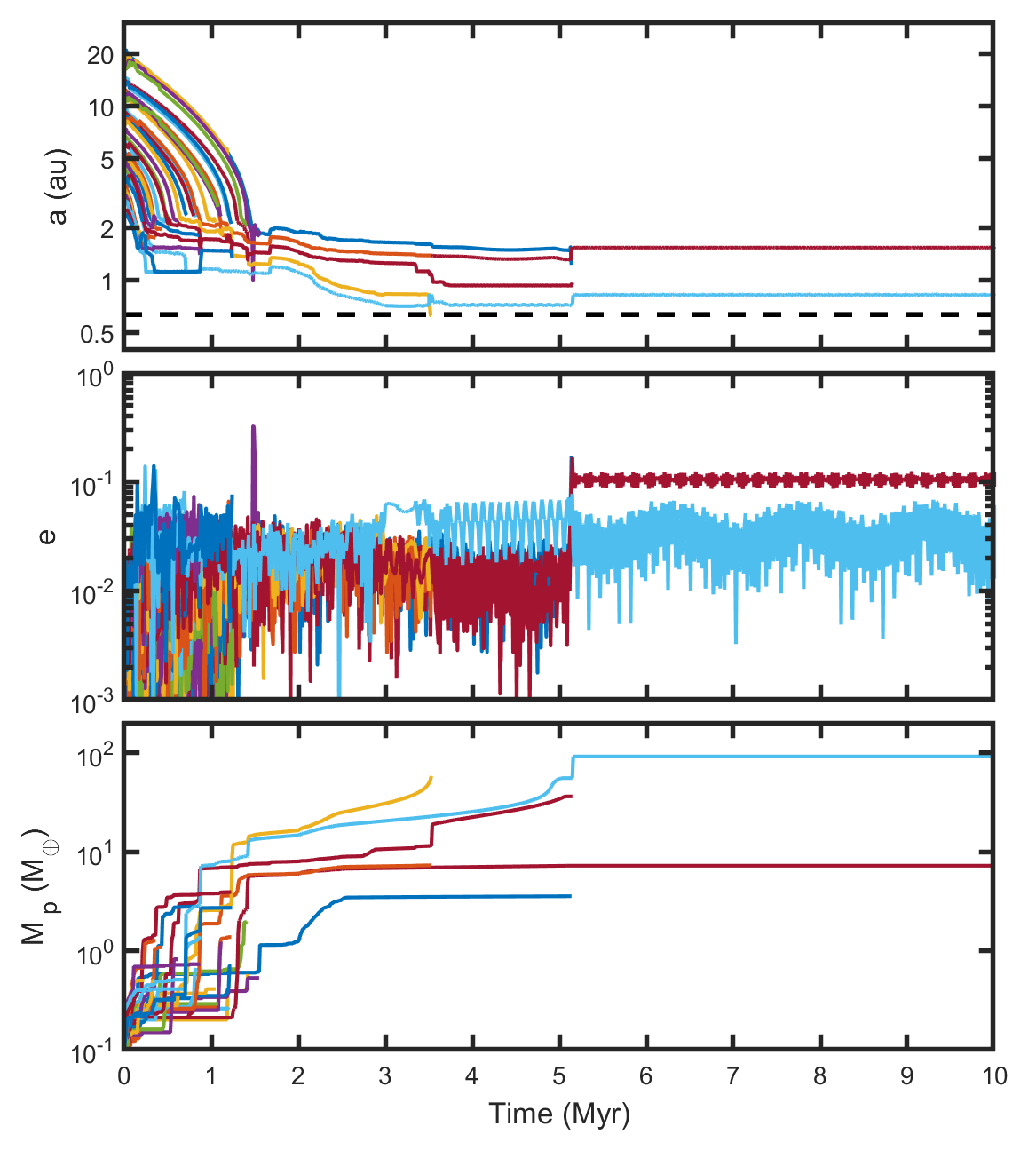}
\caption{Temporal evolution of planet semimajor axes (top), eccentricities (middle), and masses (bottom) for an example simulation around Kepler-16. The planetesimal size for this simulation was set to 100m. The dashed horizontal black line denotes the outer edge of the zone of dynamical instability.}
\label{fig:sim_k16_100m_multi}
\end{figure}

\begin{figure}
\includegraphics[scale=0.6]{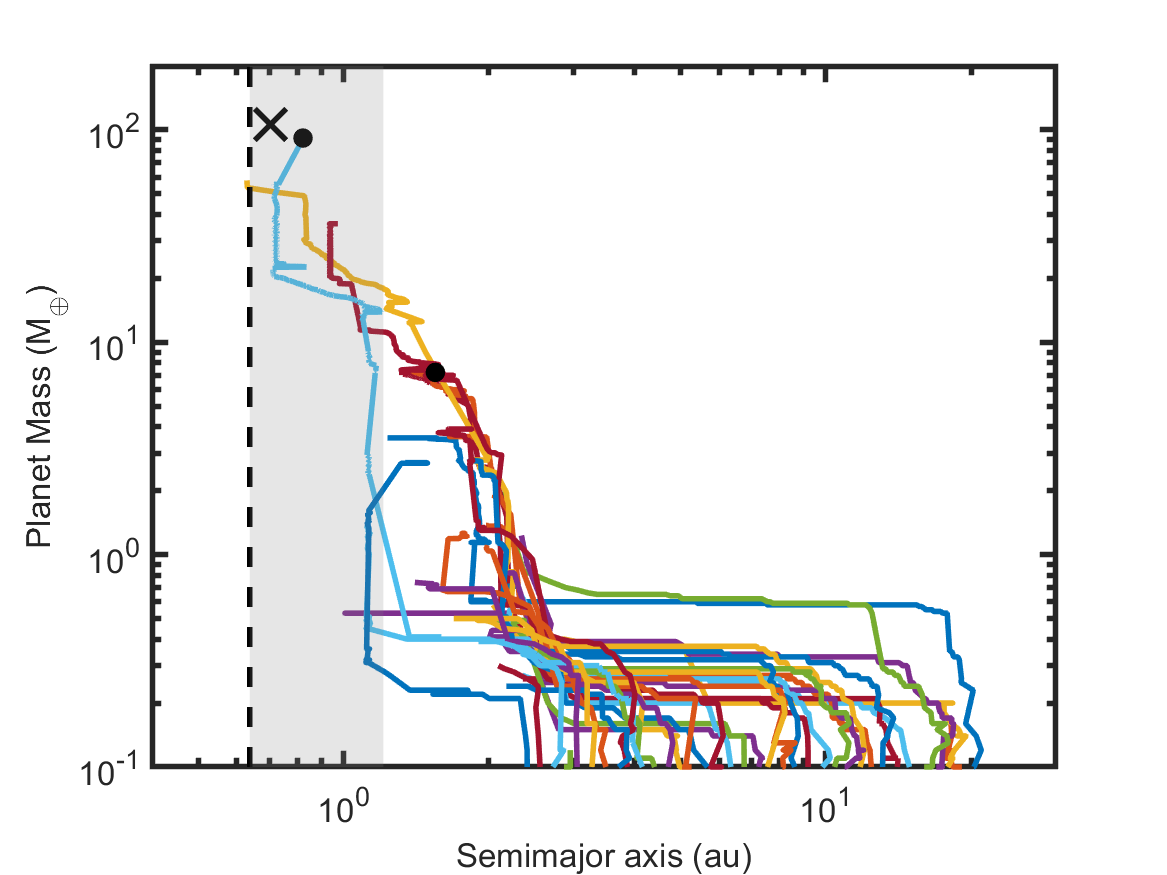}
\caption{Evolution of planet mass versus semimajor axis for the simulation shown in Fig. \ref{fig:sim_k16_100m_multi}. Filled black circles represent final masses and semimajor axes for surviving planets. The black cross shows the mass and semimajor axis of Kepler-16b. The dashed black line denotes the outer edge of the zone of dynamical instability, whilst the grey shaded region represents the cavity region out to the cavity apocentre.}
\label{fig:sim_k16_100m_mva}
\end{figure}

As was discussed in Sect. \ref{sec:sites}, simulations with 10 m planetesimals showed multiple sites of accretion, which are also seen in the example simulation shown in Fig. \ref{fig:sim_k16_10m_mva}. However, whilst simulations with 10 m planetesimals showed multiple sites of accretion, simulations with larger planetesimals found that planetesimals were mainly accreted around the cavity region and the water ice line. In Figs. \ref{fig:sim_k16_100m_multi} and \ref{fig:sim_k16_100m_mva} we show the temporal evolution and mass versus semimajor axes evolution for a simulation containing 100m planetesimals. This simulation again formed a planet that was similar to Kepler-16b.

Similar to the growth of planets in the simulation with 10m planetesimals, those planets in Figs. \ref{fig:sim_k16_100m_multi} and \ref{fig:sim_k16_100m_mva} also grew initially by accreting planetesimals in their local vicinity. However, as the planetesimals in this simulation were larger, 100m in size, accretion was slower due to larger relative velocities. This stunted the growth of the planets, which coupled with the relatively fast drift of the planetesimals, resulted in the planets reaching masses of $\sim0.5\me$. At this mass, they are able to migrate in towards the central cavity, but over longer time-scales than for those planets seen in Fig. \ref{fig:sim_k16_10m_multi}. This slow migration is shown in the top panel of Fig. \ref{fig:sim_k16_100m_multi} where the outer planet reached 0.6$\me$ and was able to push those planets interior to it, in towards the cavity through the creation of resonant chains \citep{Cossou14,ColemanNelson16}, over a 1.5 Myr time-scale. Additionally, rings of planetesimals also became trapped in resonances between the planets, reducing the possibilities of them being accreted by the migrating planets. As the planets reached the cavity region, their relative orbital spacings decreased, allowing rings of planetesimals to go unstable and be accreted by nearby planets. This can be seen by the increase in planet masses in the bottom panel of Fig. \ref{fig:sim_k16_100m_multi} as well as the increase in masses just outside the cavity region in Fig. \ref{fig:sim_k16_100m_mva}. Some of these planets were able to accrete more planetesimals than others, which allowed them to accrete gas efficiently. Similar to the other simulation described above, with multiple planets reaching super-Earth masses around the cavity, this led to numerous interactions that led to collisions with more massive planets forming.

After 2 Myr, the collisions between planets resulted in only 6 planets remaining around the cavity region. As they continued to accrete gas, one of the planets began to undergo runaway gas accretion after 3.5 Myr, unsettling the dynamical equilibrium between the planets. This resulted in two planets colliding, as well as a rearrangement of the order of the planets that ultimately led to the planet that started to undergo runaway gas accretion to be ejected from the system. The remaining planets continued to grow by accreting gas and remaining planetesimals until the end of the disc lifetime after 5 Myr. At this point, with no damping from the gas disc, the remaining planetary system went unstable after 5.1 Myr resulting in two planets colliding and another being ejected. This left a planet that was similar to Kepler-16b, though with a lower gas fraction than that formed in the simulation containing 10m planetesimals described above.

\subsubsection{Kepler-34b}

In regards to the planets forming around Kepler-34, the general formation processes were similar to that described above. As was shown in Sect. \ref{sec:sites}, the sites of accretion around Kepler-34 are similar to those around Kepler-16, with the cavity apocentre being effective for planets accreting planetesimals of all sizes, whilst smaller planetesimals are able to be accreted at larger orbital distances. The main difference to Kepler-16 in this regard, is that 100m planetesimals are just as effective at being accreted as 10m planetesimals, since both planetesimal sizes experience large gas drag forces, and subsequently have their eccentricities effectively damped that allows them to maintain small relative velocities to growing planetary embryos, enhancing their accretion potential. In terms of the evolution of the planets, this was also found to be broadly similar to that described for planets around Kepler-16, where the embryos would accrete planetesimals as they grew to terrestrial masses, before then migrating in towards the cavity region. Once there, and also en route, they accreted more planetesimals and began to accrete gas.

\begin{figure}
\includegraphics[scale=0.6]{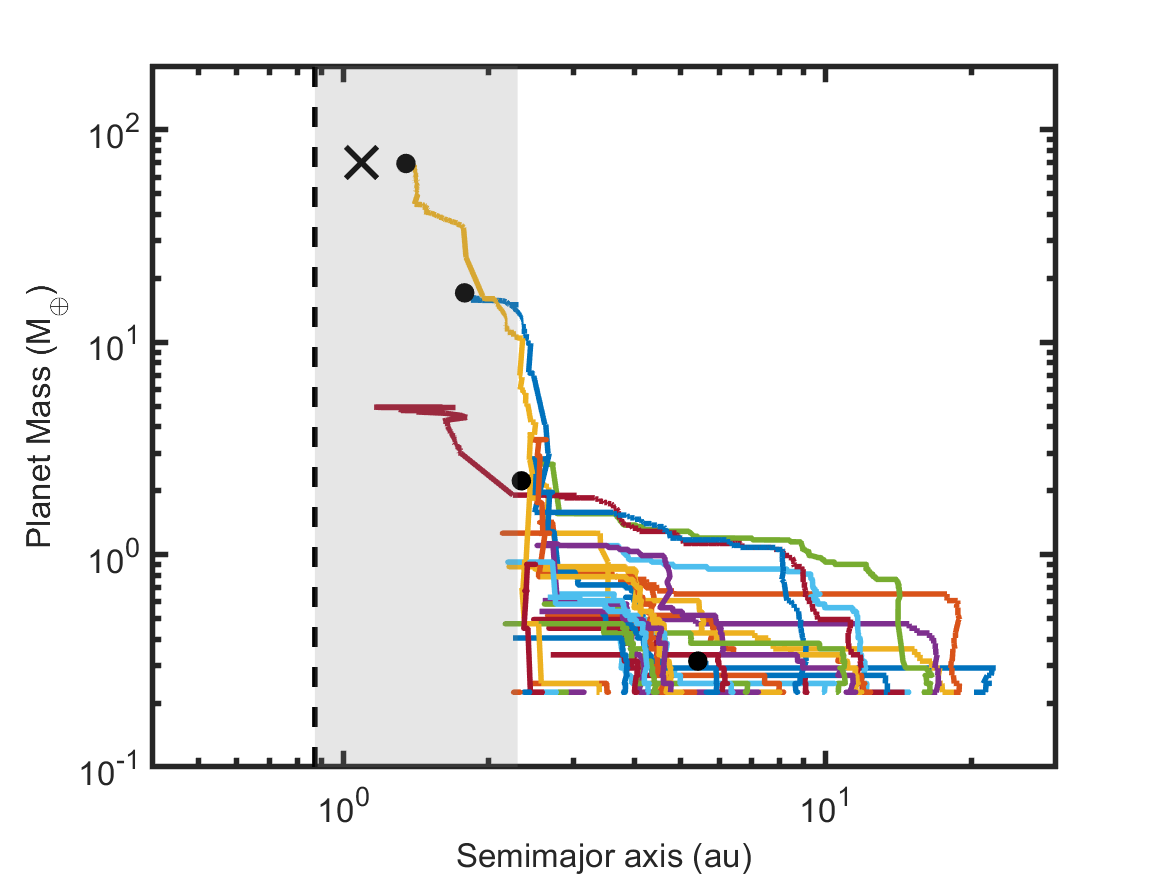}
\caption{Evolution of planet mass versus semimajor axis for an example simulation around Kepler-34. The planetesimal size was set to 100m. Filled black circles represent final masses and semimajor axes for surviving planets. The black cross shows the mass and semimajor axis of Kepler-34b. The dashed black line denotes the outer edge of the zone of dynamical instability, whilst the grey shaded region represents the cavity region out to the cavity apocentre.}
\label{fig:sim_k34_100m_mva}
\end{figure}

In Fig. \ref{fig:sim_k34_100m_mva} we show an example of the mass versus semimajor axis evolution for one of the simulations that formed a planet similar to Kepler-34b. Here, the planetesimal sizes were 100m, which allowed the planets to grow to $\sim1\me$ early on, before migrating in towards the cavity. As they reached the cavity region, they accreted more planetesimals as shepherded rings went unstable, whilst planetesimals in the vicinity were also accreted. This allowed one planet to sufficiently grow towards the end of the disc lifetime as a ring of planetesimals unaligned themselves with the depleting gas disc, allowing them to more freely interact with the neighbouring planets. Ultimately, this simulation yielded a planet of similar mass to Kepler-34b, but orbiting slightly further away. An additional two planets also survived on longer orbital periods, but nonetheless in proximity to the cavity, whilst a smaller sub-terrestrial mass planet failed to grow significantly and remained stranded far from the cavity at $\sim 5.2\au$.

Whilst the simulations were both able to form planets similar to those observed, a main difference between the planets that were able to form around Kepler-34 to those around Kepler-16, is that in the Kepler-34 systems more massive planets were able to form, including multiple giants. For some sets of parameters, this can be attributed to there being initially more material in the circumbinary discs around Kepler-34 since it is a more massive system than Kepler-16, with a combined mass of 2$\msun$ compared to 0.9$\msun$ for Kepler-16. These increases in solid material facilitated the formation of multiple giant planets in the Kepler-34 simulations, that were able to survive after the circumbinary discs had fully dispersed. However, whilst some of the discs were initially more massive, this was not the main contributing factor to the increase in planet masses in the Kepler-34 simulations. Instead, the location of the cavity in relation to the region of dynamical instability facilitates more massive planets to form around Kepler-34, since their trapping locations are situated further away which allows them to accrete significant gaseous envelopes. Additionally, the planets maintain larger dynamical spacings as they form and migrate in resonant chains. Next we will discuss this further and the resultant populations around both Kepler-16 and Kepler-34, including how different parameters affect their formation, and the final properties of the planets and planetary systems. 

\begin{figure*}
\includegraphics[scale=0.6]{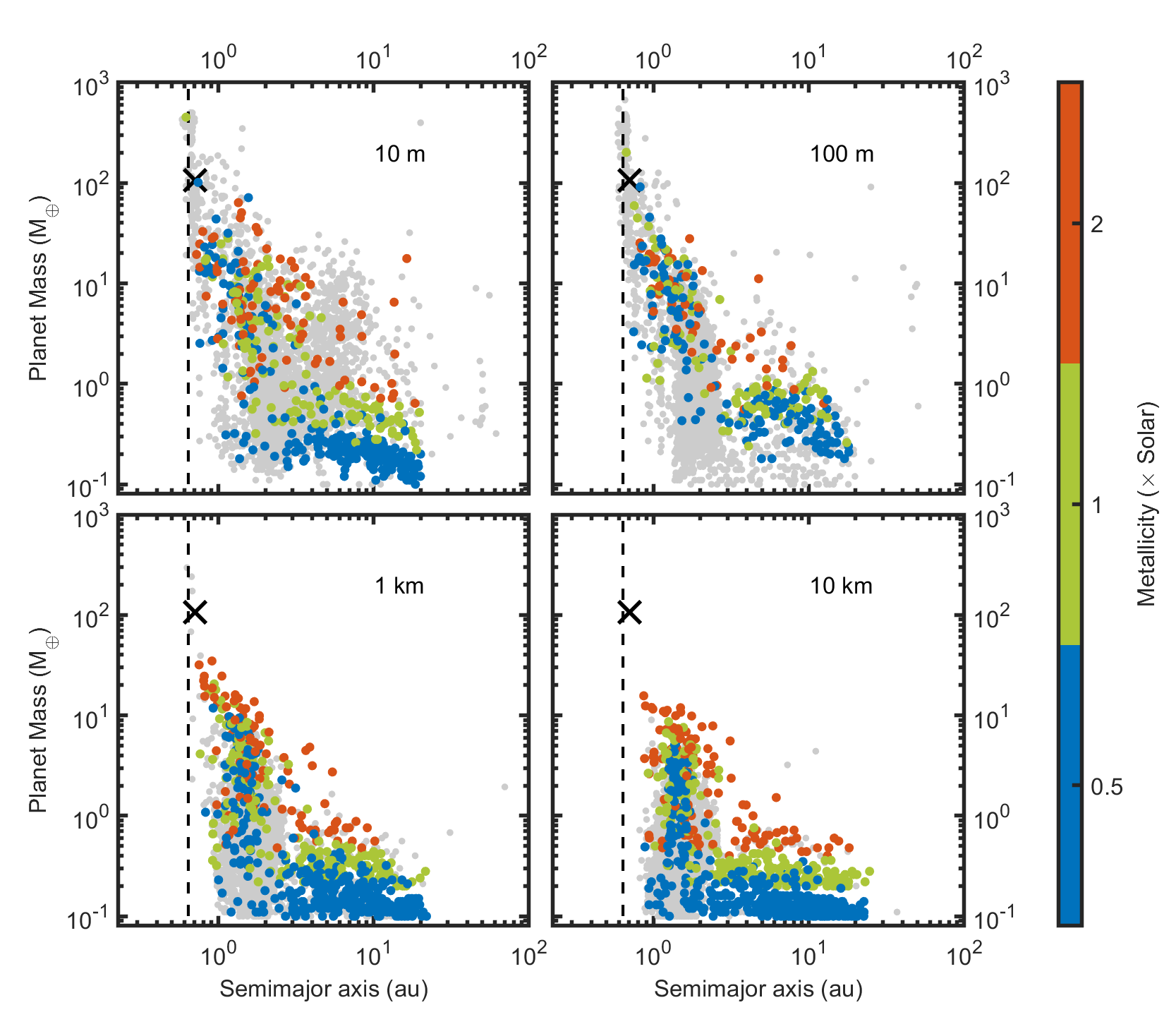}
\caption{Mass versus semimajor axis plot for all planets from the Kepler-16 simulations. Populations formed through different planetesimal sizes are shown in the different panels: 10m (top-left), 100m (top-right), 1km (bottom-left) and 10km (bottom-right). Grey points show planets that have been lost from the simulations either by collisions or ejections. Coloured points show the surviving planets with different colours representing different initial disc metallicities: 0.5$\times$ Solar (blue), 1$\times$Solar (green) and 2$\times$Solar (red). The dashed vertical black line denotes the outer edge of the zone of dynamical instability, whilst the black cross shows the mass and semimajor axis of Kepler-16b}
\label{fig:mva_k16_pltml_metals}
\end{figure*}

\subsection{Role of varying planetesimal sizes and metallicities on global populations}
\label{sec:pops}

We now examine how the final planet populations that formed around both Kepler-16 and Kepler-34 vary depending on the planetesimal sizes and the metallicities of the systems. Starting with Kepler-16, Fig. \ref{fig:accretion_sites_k16} already showed that the sites of accretion vary depending on the planetesimal size. In Fig. \ref{fig:mva_k16_pltml_metals} we show the masses versus semimajor axes for all planets formed in the simulations, with each panel representing simulations with different planetesimal sizes. Planets denoted by grey points are those that have been lost from the simulations, either through collisions with other planets or via ejections following interactions with the central binary. The colour coding for the surviving planets shows the metallicity of the circumbinary disc in which they formed, whilst the black cross shows the location of Kepler-16b. The dashed black line denotes the outer edge of the zone of dynamical instability.

As can be seen in the top panels of Fig. \ref{fig:mva_k16_pltml_metals}, showing the planet populations formed through either 10m (top-left panel) and 100m (top-right panel), there is an abundance of planets with masses 0.2--40 $\me$ orbiting just outside the cavity, extending out to $\sim2\au$. Additionally, both planetesimal sizes were able to effectively form multiple giant planets within the populations as a whole, with the majority being ejected from the system after interacting with the central binary stars. However, when moving to the lower panels of Fig. \ref{fig:mva_k16_pltml_metals} showing simulations with 1km (bottom-left panel) and 10km (bottom-right panel) planetesimals, it is clear that the formation efficiency of planets was severely reduced. Indeed, only a couple of giant planets were able to form in simulations with 1km planetesimals, whilst no giants could form from 10km planetesimals. Additionally, whilst metallicity only played a minor role in the types of planets that form in simulations with 10m or 100m planetesimals, it is clear that for 1km and 10km planetesimals, the metallicity of the system significantly increases the growth prospects of planets. This is understandable since the metal rich discs have more solid mass that can be accreted, and so even with the reduced accretion efficiencies, Neptune-mass planets were able to form in such discs. But with few, if any, giant planets forming in these systems, this adds further credence to the notion that large kilometer-sized planetesimals and above are not the main providers of solid mass in forming planets and planetary systems, with more smaller planetesimals, possibly after erosive collisions, being a more viable prospect.

\begin{figure*}
\includegraphics[scale=0.6]{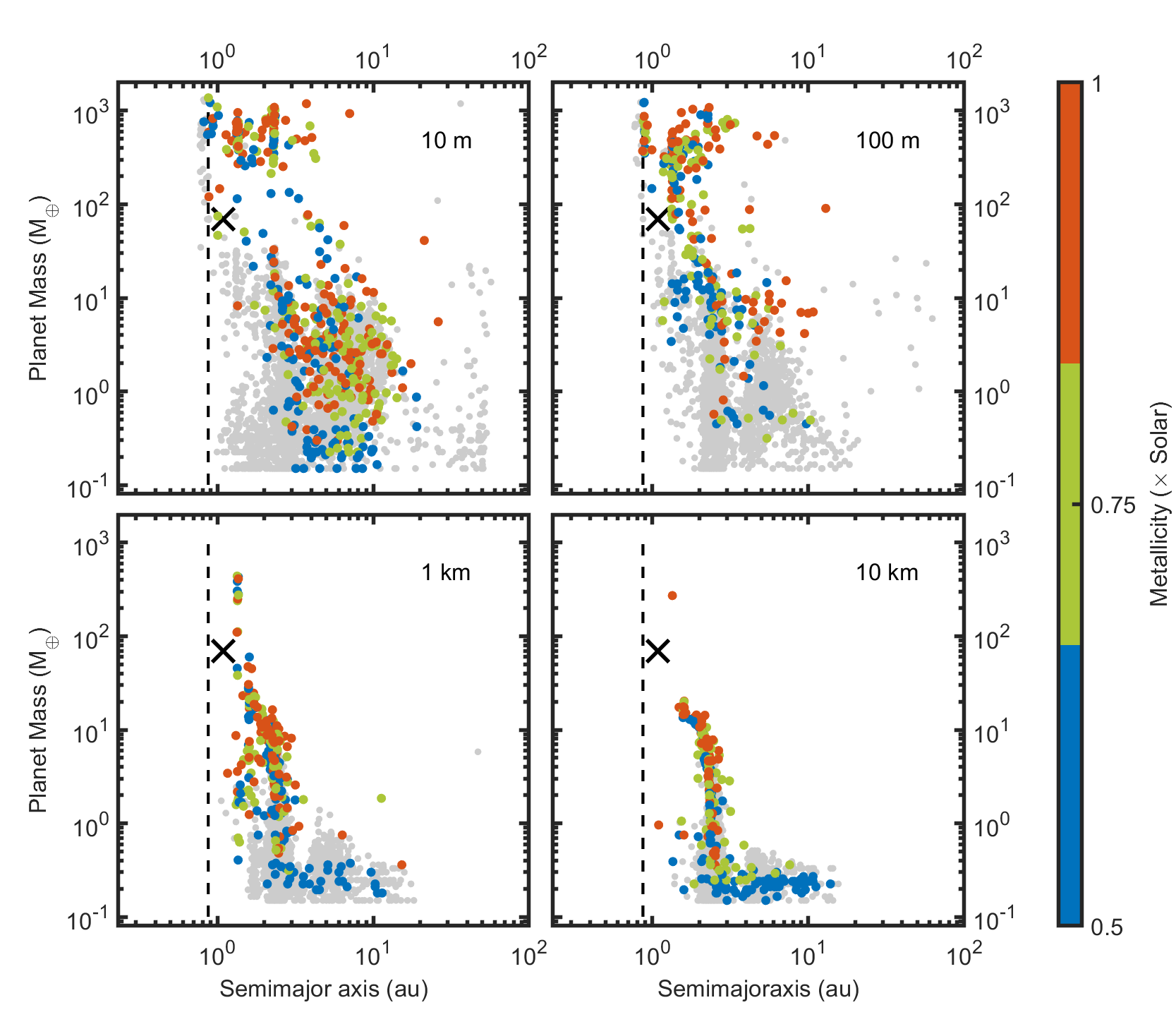}
\caption{Same as Fig. \ref{fig:mva_k16_pltml_metals} but for Kepler-34.}
\label{fig:mva_k34_pltml_metals}
\end{figure*}

The trends observed in Fig. \ref{fig:mva_k16_pltml_metals}, in regards to the effects of planetesimal sizes and metallicity on the planets that form around Kepler-16, are also apparent in the simulations for Kepler-34. Figure \ref{fig:mva_k34_pltml_metals} shows the masses versus semimajor axes for all planets formed in the simulations around Kepler-34, with the different panels again denoting the planetesimal sizes for those planets. Planets that are coloured grey are those that are lost in the simulations, whilst the other colours represent the metallicity of those discs. The dashed black line again denotes the stability limit, whilst the black cross shows the location of Kepler-34b. The increases in planet mass can be easily seen here when compared to those around Kepler-16, especially evident in the top panels that show planets that formed with small planetesimals (<1km). Specifically, giant planets were able to easily form as once they had accreted planetesimals, they were able to grow in a more stable environment around the cavity region, since their migration was stalled further from the zone of dynamical instability. Indeed, the cavity apocentre for the discs around Kepler-34 is located 2.6 times further away from the central binary than the outer edge of the zone of dynamical instability. For Kepler-16, the cavity apocentre is only located 1.9 times further away, allowing planets to have their migration stalled significantly closer, making them more susceptible to ejection if they are perturbed by other planets. Ultimately, this made it more difficult for mutual planet interactions to force one of the planets to interact with the binary stars and be ejected from the Kepler-34 systems. Additionally, with the Kepler-34 stars being $\sim2.3\times$ more massive than those around Kepler-16, this resulted in smaller mass ratios for equivalent planets. With smaller mass ratios, the planets would be located dynamically further apart when trapped in resonances. This makes it more difficult for those planets to significantly perturb each other so that they interact with the central stars and be ejected. The combination of both of these effects led to fewer planets being ejected around Kepler-34 and allowed more planets to become giant planets as seen in the top panels of Fig. \ref{fig:mva_k34_pltml_metals}. This occurred for all of the metallicities tested since they all had sufficient numbers of planetesimals, but was more prevalent for higher metallicities.

Looking at planets with lesser masses in Fig. \ref{fig:mva_k34_pltml_metals}, there is also an abundance of terrestrial--Neptune-mass planets for those that formed with 10m planetesimals. These planets extend from just exterior to the cavity and water ice line locations, to around $\sim10\au$, and are typically planets that were unable to accrete enough planetesimals as they drifted by in the first 0.25 Myr of the simulations. This then stopped them from being able to accrete enough gas to undergo runaway gas accretion. Interestingly, the simulations that formed planets with 100m planetesimals (top-right panel), contained super-Earth and Neptune-mass planets over the same range, but also exhibited a dearth of planets there for terrestrial mass planets. This is a result of the planets being able to efficiently accrete planetesimals over longer time-scales, resulting in more of them being able to reach super-Earth and Neptune masses. This is similar to that found when planets formed through pebble accretion \citepalias[see Fig. 13 of][]{Coleman23}, where few terrestrial mass planets survived until the end of the simulations, but a large number of super-Earths and Neptune-mass planets were able to do so. Additionally, these results and that of the pebble accretion scenario are consistent with observations that indicate that low-mass planets orbiting near the central binary may be rare \citep{Martin21}.

Moving to the lower panels of Fig. \ref{fig:mva_k34_pltml_metals}, the distribution of planets appear similar to that seen around Kepler-16, with planets up to a few Neptune masses forming and migrating in to the cavity region, orbiting just exterior to it. The only difference between the two systems, is that a few individual giant planets were able to form around Kepler-34 due to the increase in initial solid mass. For both Kepler-16 and Kepler-34, there are few planets more massive than Earth, located with semimajor axes $>5\au$.

\subsubsection{Comparison between Planetesimal and Pebble Accretion}

Whilst the figures above show the populations for both Kepler-16 and Kepler-34 as a function of the planetesimal size, \citetalias{Coleman23} explored the formation of those systems through pebble accretion. Specifically, Figs. 9 and 13 of \citetalias{Coleman23} show the mass versus semimajor axes for all planets formed around Kepler-16 and Kepler-34 through pebble accretion. Interestingly, for Kepler-16 the population of planets formed through pebble accretion appears similar to those formed via either 10m or 100m planetesimals here. All three populations were able to efficiently form super-Earths--Saturn mass planets that ended their migration around the cavity region. Additionally, a number of giants were able to form, however in all three populations, most were ejected from their systems. These characteristics are not unexpected, since the accretion efficiencies of pebbles and both planetesimal sizes are similar \citep{Coleman19,Brugger20}. For larger planetesimals, whilst their planet populations occupied similar semimajor axes to those that formed through pebble accretion, the lack of accretion efficiency for those planetesimals stopped more massive planets forming, reducing their ability to match observed planet properties.

For Kepler-34, there is a similar pattern with the population of planets formed through pebble accretion, exhibiting similar characteristics to those formed through small planetesimals here. However, since most planets in the pebble accretion simulations were able to accrete significant amounts of pebbles, their final populations were more similar to the population that included 100m planetesimals here. Specifically, both populations contained giant planets, and super-Earths--Neptune mass planets plentifully, whilst they also contained few terrestrial mass planets. As mentioned above, this was a key difference between the populations involving 10m and 100m planetesimals. This highlights that the accretion efficiency of pebbles is more similar to that of 100m planetesimals, with 10m planetesimals being too mobile for all planets to be able to accrete significant quantities and sufficiently grow in mass. For larger planetesimals, the resultant planet populations were not comparable to that formed through pebble accretion, due to the lack of giant planets being able to form with 1km or 10km planetesimals. This further highlights the differences in accretion scenarios between traditionally large planetesimals and smaller sized objects such as pebbles or small planetesimals.

\subsection{Overall distributions of planets}

Having shown above the populations of planets that formed around Kepler-16 and Kepler-34, we now explore the distributions of those planets that orbit close to the central stars around the cavity region. We limit our analysis of the distributions to planets that have orbital periods less than 3 yrs, and masses greater than an Earth mass. Given that as Sects. \ref{sec:examples} and \ref{sec:pops} show that planet migration is important in circumbinary systems and that most planets orbit near the cavity, these limits encompass the vast majority of planets in that mass range. We begin by discussing the mass distributions, before examining water fractions and the existence of resonances.

\subsubsection{Mass distributions}

\begin{figure}
\includegraphics[scale=0.6]{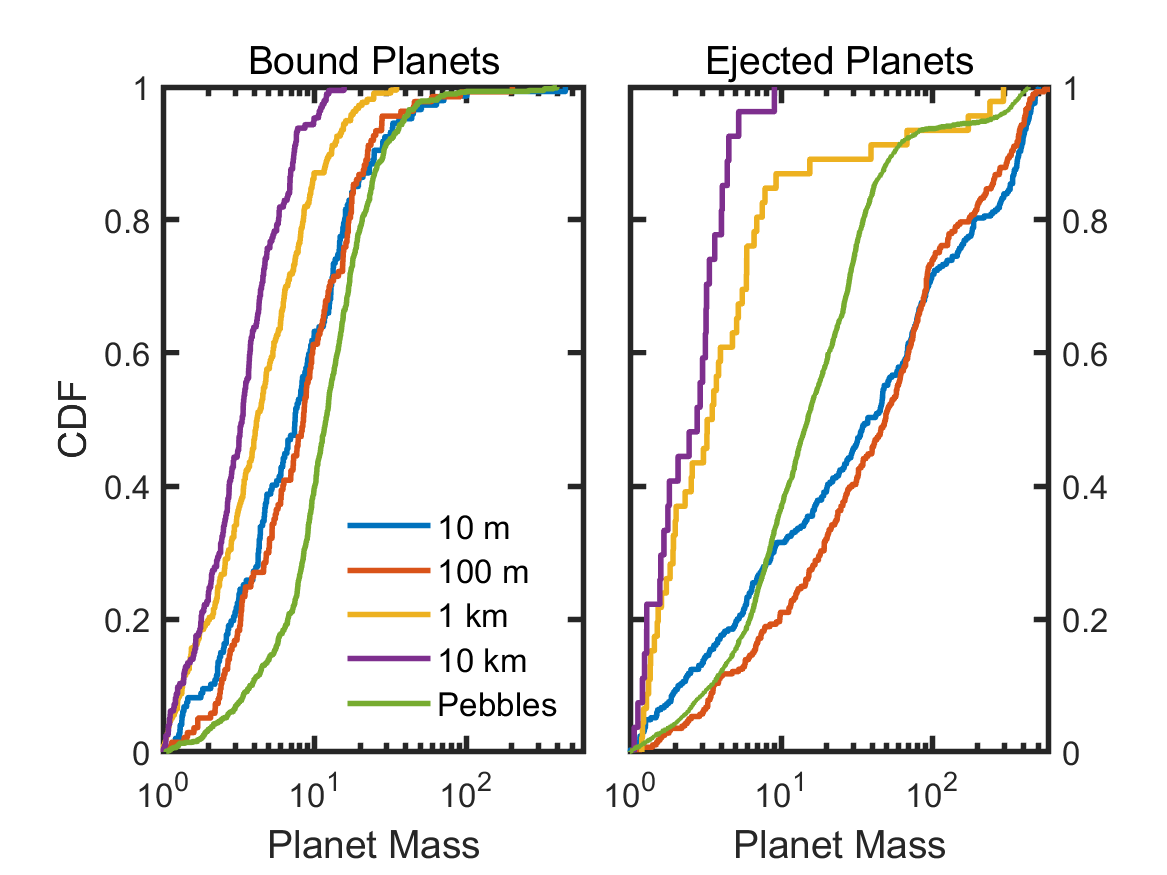}
\caption{Cumulative distribution functions of planet masses for planets that formed in the Kepler-16 simulations. The left-hand panel shows those planets that remain bound with periods less than 3 yr and masses greater than 1$\me$ whilst the right-hand panel shows the distributions of planets that have been ejected. The different colours show the planetesimal sizes: 10m (blue), 100m (red), 1km (yellow) and 10km (purple). The green line shows a similar distribution for planets that formed through pebble accretion \citepalias{Coleman23}.}
\label{fig:cdf_k16_masses}
\end{figure}

To highlight the differences in planet masses that form in simulations as a function of the planetesimal size, Fig. \ref{fig:cdf_k16_masses} shows cumulative distribution functions for planet masses for masses $m_{\rm p}>1\me$ that formed around Kepler-16. Different planetesimal sizes are denoted by different colours with 10m represented by blue lines, 100m by red lines, 1km by yellow lines, and 10km by purple lines. The green line shows the distributions that arose through the pebble accretion scenario \citepalias{Coleman23}. The left-hand panel shows the distributions for all surviving bound planets whilst the right-hand panel shows the distributions for planets ejected from the systems. The bound distribution is limited to only include planets with orbital periods less than 3 years. Looking at the left-hand panel showing the bound planets, it is clear that the mass distributions for 10m and 100m planetesimals are similar with large numbers of super-Earths and Neptune mass planets, as well as a few giant planets remaining bound. Whilst the 10m and 100m distributions have similar accretion efficiencies, the reduction for more massive planetesimals is also evident, with the distributions moving to lesser masses. Indeed for simulations with 10m and 100m planetesimals, 44 per cent of the surviving bound planets had masses $m_{\rm p}>10\me$, whilst for those simulations with 1km and 10km, this dropped to 18 and 7 percent respectively. This is again consistent with previous studies around single stars using planetesimal accretion with different sized planetesimals that found that larger planetesimals struggled to form more massive planets \citep{ColemanNelson14,ColemanNelson16,ColemanNelson16b}.

Comparing the distributions to that which formed from the pebble accretion scenario (green line), it is clear that the pebble accretion distribution was most similar to those that formed through 10m or 100m planetesimals. As discussed above, this is not unexpected since the accretion efficiencies are high for all three accretion scenarios. However, the pebble accretion scenario yielded a larger number of super-Earth mass planets since most planets were able to accrete significant quantities of pebbles, increasing their mass to near the pebble isolation mass \citep{Ataiee18,Bitsch18}. This was not the case for the populations that used smaller planetesimals since the planets were able to continuously accrete planetesimals, especially when shepherded rings went unstable, that allowed the planets to reach higher masses. Additionally, due to the increased stochastic nature of planetesimal accretion, some planets accreted fewer planetesimals and remained at lower masses, giving a larger spread in the mass distributions as seen in Fig. \ref{fig:cdf_k16_masses}.

\begin{figure}
\includegraphics[scale=0.6]{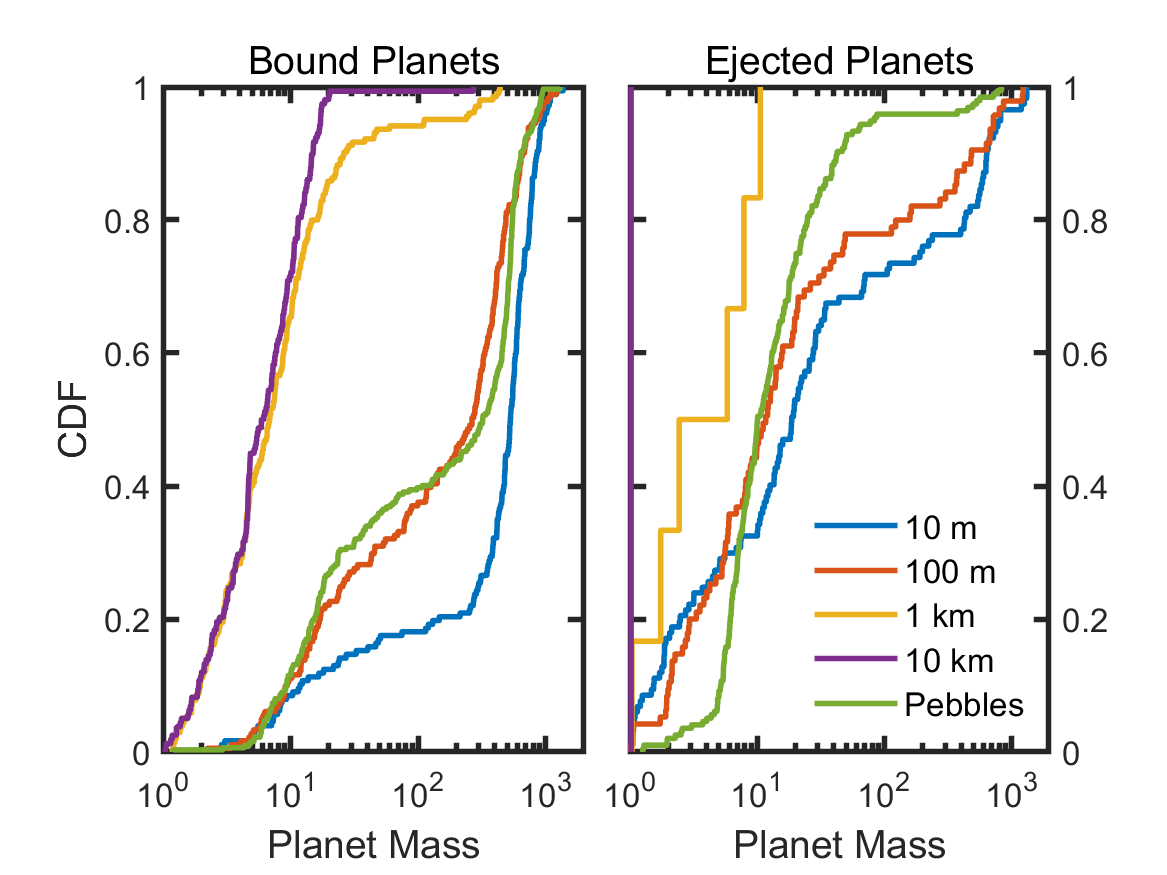}
\caption{Same as Fig. \ref{fig:cdf_k16_masses} but for planets that formed around Kepler-34.}
\label{fig:cdf_k34_masses}
\end{figure}

The lack of formation efficiency of more massive planets for simulations with larger planetesimals is also evident in the right-hand panel of Fig. \ref{fig:cdf_k16_masses} showing the distributions for ejected planets. For simulations with 10km planetesimals, no planets with masses $m_{\rm p}>10\me$ were ejected, since few of those planets were able to form, and mutually interact to cause some of the planets to be ejected by one of the binary stars. Indeed, only 0.26 planets with masses $m_{\rm p}>1\me$ were ejected when forming planets with 10km sized planetesimals. For simulations with 1km planetesimals as shown by the yellow line, 0.44 planets were ejected on average per system, including most giant planets that were able to form. When looking at the smaller planetesimals, it is again clear that the distributions of ejected planets that formed by either 10m or 100m planetesimals are similar, highlighting the similar overall accretion and formation efficiencies for those planets. Indeed we find that they ejected 2.68 and 3.14 planets per system respectively. Additionally, the distributions of ejected planets move to more massive planets since many of those planets were able to form, but were ejected before they could undergo significant runaway gas accretion. Note that the peak around super-Earth mass planets ejected from the systems seen in previous works \citep[e.g.][]{Coleman24,Coleman24FFP,Coleman25FFP}, as well as the populations that arose from the pebble accretion \citepalias[as shown by the green line][]{Coleman23} is not evident here, since planetesimal accretion continues to much higher masses before an isolation mass reached, unlike the pebble isolation mass seen in those works. The enhanced drift of the planetesimals, also aids in increasing planetary masses once shepherded rings go unstable. Interestingly, the distribution that arose from pebble accretion contained 3.76 planets per system on average, again similar to that arising from the smaller planetesimal distributions studied here.

Whilst Fig. \ref{fig:cdf_k16_masses} showed the mass distributions for the populations around Kepler-16, Fig. \ref{fig:cdf_k34_masses} shows the distributions for the planets that formed around Kepler-34. The colour scheme is the same as that for Fig. \ref{fig:cdf_k16_masses} with green showing the distribution from the pebble accretion scenario \citepalias{Coleman23}, and then blue to purple showing the different planetesimal sizes (10m to 10km). Again, we limit our distributions to only those planets greater than $1\me$, and with orbital periods less than 3 yrs. Looking at the left-hand panel showing the bound planet distributions, the effect of the planetesimal sizes is more pronounced than for that seen around Kepler-16. With smaller planetesimals, the majority of planets around the cavity region have masses $m_{\rm p}\ge100\me$ for both the 10m ($\sim80\%$) and 100m ($\sim60\%$) planet populations, where as only $\sim$few per cent of planets around Kepler-16 were of this mass. For both the 10m and 100m populations, there is also a larger number of planets in the distributions with masses $m_{\rm p}\le20\me$, whilst there is also a reduction of planets between 20--100$\me$, indicative of the efficacy of planets undergoing runaway gas accretion and quickly bypassing this mass range as they grow. This was not the case for those planets forming around Kepler-16, since mutual interactions between planets would typically result in them interacting with the central stars and being ejected from the system. For the planet populations arising from larger planetesimal sizes, they occupy a continuous distribution up to $\sim20\me$, except for $\sim10\%$ of planets that were able to undergo runaway gas accretion in the 1km planetesimal population. This further highlights the reduced formation efficiency when accreting large planetesimals, especially those of the size that form in gravitational collapse/streaming instability simulations \citep[$\ge10$ km, e.g.][]{Johansen12,Simon16,Simon17,Abod19,Li19}.

When comparing the distributions around Kepler-34 to that which formed through pebble accretion \citepalias{Coleman23}, we find that there is good agreement between the planets that formed through 100m planetesimals and from pebble accretion. This is also realised by comparing the populations as a whole (by comparing the top-right panel of Fig. \ref{fig:mva_k34_pltml_metals} to Figure 13 of \citetalias{Coleman23}), which also show remarkable similarities, including the presence of multiple giant planets, and the lack of terrestrial planets. This highlights the similarities in the accretion efficiencies between the two regimes. This was not the case for the population formed through smaller 10m sized planetesimals as a greater proportion of giant planets formed in those simulations, whilst there was a significant reduction in accretion, and subsequently giant planets, when using larger kilometer sized planetesimals.

Moving to the right-hand panel of Fig. \ref{fig:cdf_k34_masses}, where we show the distributions of ejected planets from the Kepler-34 simulations, like Kepler-16 we find similar distributions of planets as a function of their mass were ejected when using smaller 10m or 100m planetesimals. Interestingly, no planets above $1\me$ were ejected when using 10km planetesimals, whilst few were ejected when using 1km planetesimals (0.07 per system). This is due to too few planets of significant mass forming in those individual simulations, reducing the frequency and strength of dynamical interactions between planets that forces some of the planets to interact with the central stars and be ejected from the systems. Additionally, with the cavity edge being located far from the zone of dynamical instability, the planets typically stalled their migration there, and so strong dynamical perturbations would have been required to force them to interact with the instability region.

For the distributions from smaller planetesimals, we find that they ejected 1.3 and 1.06 planets above 1$\me$ per system for 10m and 100m sized planetesimals respectively. The majority of ejected planets had masses $m_{\rm p}\le 40\me$, with a consistently increasing distribution up to that mass regime. There is then a reduction in the frequency of ejected planets between $40\me$--1$M_{J}$ since this is the region where planets undergo runaway gas accretion, quickly gaining mass and becoming a giant planet. Once the giant planets have formed, they then accrete slowly, allowing many of them to be ejected from the system through dynamical interactions. These distributions are similar to that found from the pebble accretion scenario \citepalias[as shown by the green line,][]{Coleman23}, where an average of 1.38 planets above 1$\me$ were ejected per simulation. However, the pebble accretion scenario shows a larger abundance of planets between $\sim$few$\me$--40$\me$, representative of the pebble isolation mass where planetary growth transitions from a fast regime through pebble accretion to a slower accumulation of gas \citep{Coleman25FFP}.

\begin{figure}
\includegraphics[scale=0.6]{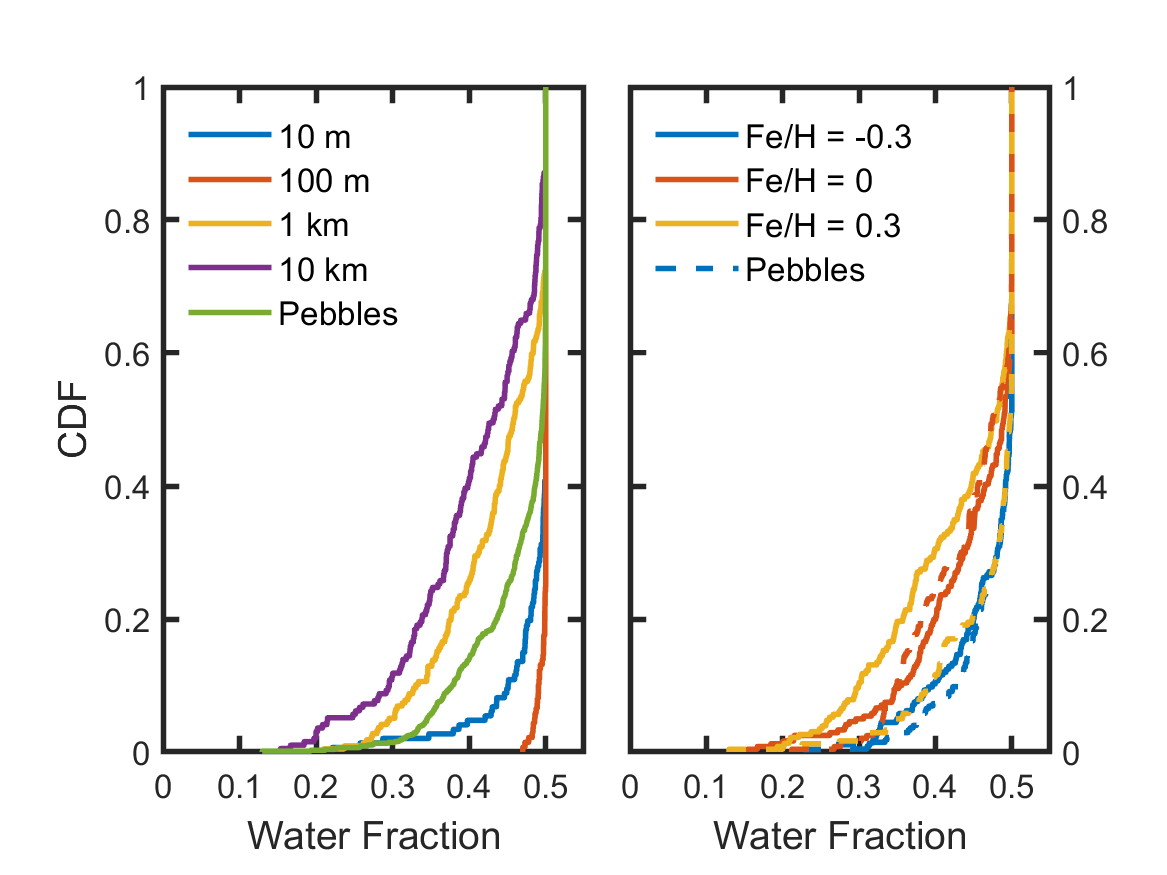}
\caption{Cumulative distribution functions of planet water fractions for planets that formed in the Kepler-16 simulations, and had final orbital periods less than 3 yr and masses above 1$\me$. The left-hand panel shows the distributions as a function of the planetesimal sizes: 10m (blue), 100m (red), 1km (yellow) and 10km (purple). The green line shows the distribution that arose from the pebble accretion scenario presented in \citetalias{Coleman23}. The right-hand panel shows the distributions as a function of metallicity with blue lines showing for 0.5$\times$ Solar, red lines for Solar, and yellow lines for 2$\times$ Solar. Solid lines show the result from this work for all planetesimal sizes, whilst dashed lines show the results of the pebble accretion scenario \citepalias{Coleman23}.}
\label{fig:cdf_k16_water}
\end{figure}

\begin{figure}
\includegraphics[scale=0.6]{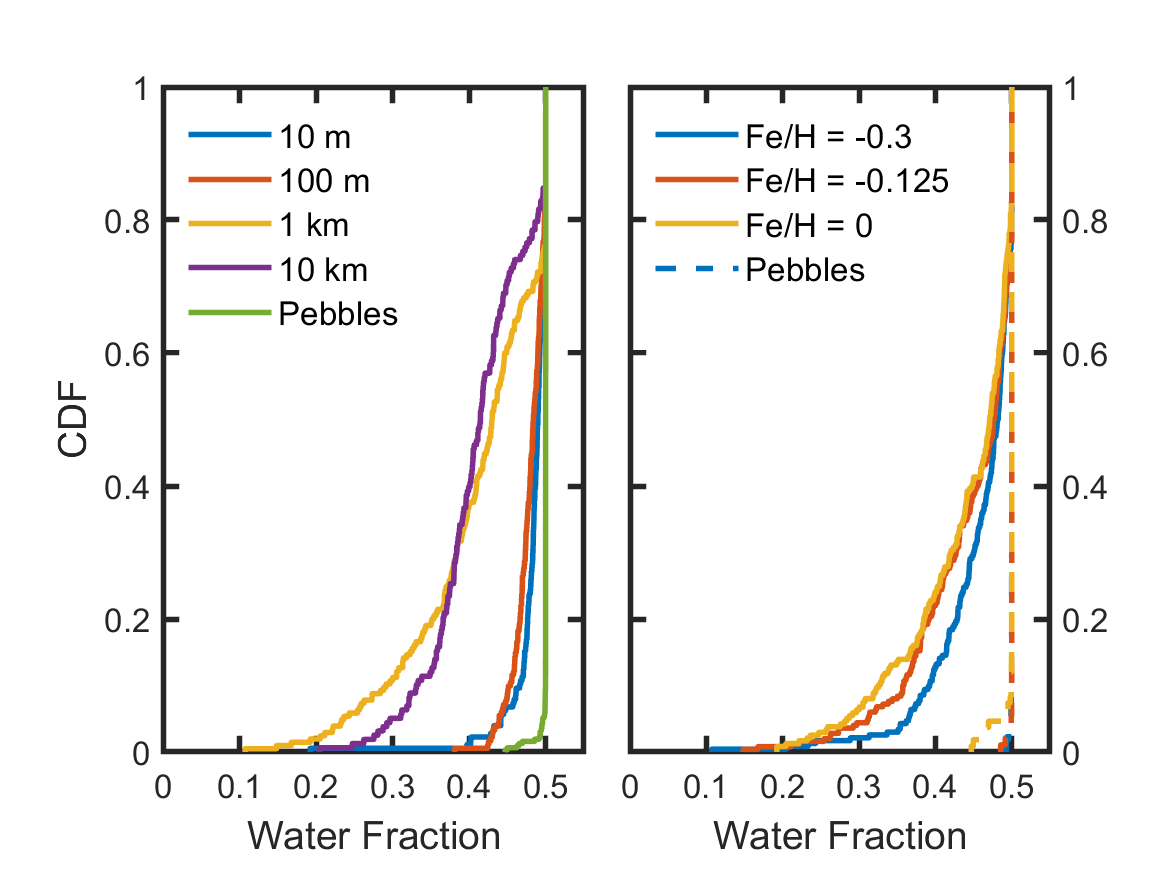}
\caption{Same as Fig. \ref{fig:cdf_k16_water} but for planets that formed around Kepler-34.}
\label{fig:cdf_k34_water}
\end{figure}

\subsubsection{Water Fractions}

We now look at how the water fractions of planets varies across the systems, and as a result of the mode of accretion. Figure \ref{fig:cdf_k16_water} shows the cumulative distribution functions of the water fractions for all surviving planetary cores around Kepler-16 with periods $P\le3\rm yr$ and masses $m_{\rm p}\ge1\me$. The left-hand panel shows the water fractions for planets as a function of the planetesimal size, whilst the right-hand panel shows the distributions as a function of the disc metallicity. In the left-hand panel, the results from the pebble accretion scenario \citepalias{Coleman23} is shown by the green line, whilst in the right-hand panel, they are denoted by the dashed lines. Looking at the effects of the planetesimal sizes shown by the left-hand panel of Fig. \ref{fig:cdf_k16_water}, there is a difference between those planets that formed through smaller planetesimals and those with larger planetesimals. Planets that formed through smaller 10m or 100m planetesimals contained high water fractions, since the reservoirs of planetesimals situated outside the water iceline were much more readily available for accretion due to their increased mobility as discussed previously. For the larger planetesimals, the reduction in mobility meant that those planetesimals weren't accreted as efficiently, and so planetary water fractions can be found to be lower, since those planets accreted a larger fraction of their solid mass from closer to the cavity where the planetesimals formed water-poor. It is also worth noting, that those planets were significantly less massive than those that formed with smaller planetesimals, as was shown in Figs. \ref{fig:mva_k16_pltml_metals} and \ref{fig:cdf_k16_masses}. Interestingly, the distribution of planets from the pebble accretion scenario, shown by the green line, are more similar to that found for the smaller planetesimals in that the planets are more water rich. However with some planets accreting pebbles from near the cavity which is interior to the water iceline and so the pebbles that were accreted were water poor.

Moving to the right-hand panel of Fig. \ref{fig:cdf_k16_water} showing the distributions as a function of the metallicity, we find that as the metallicity increases, the water fractions of planets decreases. This is due to a couple of reasons. Naturally as the amount of solids increases, then there are more planetesimals initially located closer to the cavity where their accretion efficiency is greater due to the shorter orbital periods and interaction times. Whilst, similarly there are more planetesimals situated further from the cavity where they would be water rich, their accretion efficiency is still diminished due to the still larger relative velocities and their interaction times with planets still being large. The second reason for an increase in the number of water-poor planets, is that with the added metallicity, the opacity of the disc increases, that results in larger disc temperatures. This allows more planetesimals to form as solid rocks rather than having a significant water component, and so with a greater fraction of the planetesimal population being water-poor, it is not unexpected that this trend is carried over into the planet population. When comparing to the pebble accretion scenario, the trend is still there, however not as consistent. The distributions from the metal poor disc is reduced compared to the more metal rich distributions. However the planets in the solar metallicity distribution are less water rich than those in the increased metallicity distribution, highlighting the complexity between the disc being hotter and more pebbles being water poor, versus there being an increased abundance of pebbles that can be accreted by planets further out in the disc. Ultimately though, the differences are only on the order of few per cent, and in all of the distributions, the majority of planets contain large quantities of water, with 90$\%$ containing at least 25$\%$ water fractions.

The trends found in Fig. \ref{fig:cdf_k16_water} can also be found in Fig. \ref{fig:cdf_k34_water}, showing the water fractions for planets forming around Kepler-34. Like the distributions around Kepler-16, the planets that formed through large 1km or 10km sized planetesimals had lesser water fractions than planets that formed through smaller 10m or 100m planetesimals. This was again due to the lack of accretion efficiency for those planets, arising from the lack of mobility for the planetesimals, and then compounded by fewer massive planets forming and migrating. For the planets that formed through smaller planetesimals, they again contained larger water fractions since they accreted more icy planetesimals from either far out in the disc, or after the planetesimals had migrated into the inner regions. Comparing the distributions to that which formed through pebble accretion (green line), they all contain more planets that have lesser water fractions. Indeed, the water fractions for the vast majority of planets that formed through pebble accretion had near 50$\%$ water fractions since they mainly accreted icy pebbles outside the water iceline. For the Kepler-34 system, this was further facilitated by the outward migration region due to the changes in opacity around the water iceline being effective at stalling terrestrial and super-Earth mass planets. This allowed them to mainly accrete icy pebbles until they reached the pebble isolation mass, or became massive enough for their corotation regions to saturate and then begin migrating inward again.

Looking at the right-hand panel of Fig. \ref{fig:cdf_k34_water} showing how the distribution of water fraction varies with metallicity, we can see that for the planets that form around Kepler-34, there are similar differences in the distributions as a function of metallicity to that seen for Kepler-16. Indeed, the blue line showing the lowest metallicity explored here at 0.5$\times$Solar, shows similar distances to the yellow line representing Solar metallicity, to that seen in the right-hand panel of Fig. \ref{fig:cdf_k16_water} for the same metallicity differences. The one main difference to that of Kepler-16 is that the distributions for planets formed through pebble accretion are nearly all 50$\%$ water fractions, apart from a few planets in the Solar metallicity case. This contrasts with that seen in Fig. \ref{fig:cdf_k16_water} where the effects of metallicity was similar across both pebble and planetesimal accretion scenarios. This again further highlights the role that migration traps played in maintaining planetary orbits in the water rich regions of their circumbinary discs when undergoing pebble accretion.

\subsubsection{Resonant pairs}

Numerous single star systems contain multiple planets that are thought to be in resonance, i.e. where integer period ratios have been observed (e.g. Kepler-223; \citet{Mills16}, Trappist-1; \citet{GillonTrappist17}, to name a couple). However, such systems have yet to be observed in circumbinary systems, although only two circumbinary systems are known to harbour multiple planets (Kepler-47 \citep{Orosz12_k47,Orosz19}, and TOI-1338/BEBOP-1 \citep{Standing23}). Previous circumbinary planet formation simulations using pebble accretion as the source of solid growth for planets were able to form multiple planets in resonant configurations around Kepler-16 and Kepler-34 \citepalias{Coleman23}, including first-order, second-order and coorbital resonances.

To determine whether neighbouring planets were in resonance, we checked if resonant angles for specific resonances were librating over a 0.1 Myr time period after the simulations had ended. We checked all first-order resonances between 2:1 and 10:9, and define them as being in resonance if their libration amplitudes did not exceed 330 deg. Similar to \citetalias{Coleman23}, we find a large number of resonant pairs across all of the planetesimal regimes, with the resonant pairs being situated near the central cavity. Additionally, similar to Figure 11 of \citetalias{Coleman23}, a wide variety of degrees of resonance were present, as well as a large diversity in amplitudes of libration. Indeed, the amplitudes of libration were typically larger than for those seen in the pebble accretion scenario, since the simulations here were only run for 10.1 Myr, whereas the pebble accretion scenario simulations ran for 100 Myr due to the smaller $N$-body computational costs. Therefore, for the resonant pairs presented here, we would expect those with larger amplitudes of libration to dissipate and move out of resonance, as was noted in \citetalias{Coleman23} where a sixth of all resonant configurations near the cavity were lost when evolving the simulations for 100 Myr.

\begin{figure}
\includegraphics[scale=0.6]{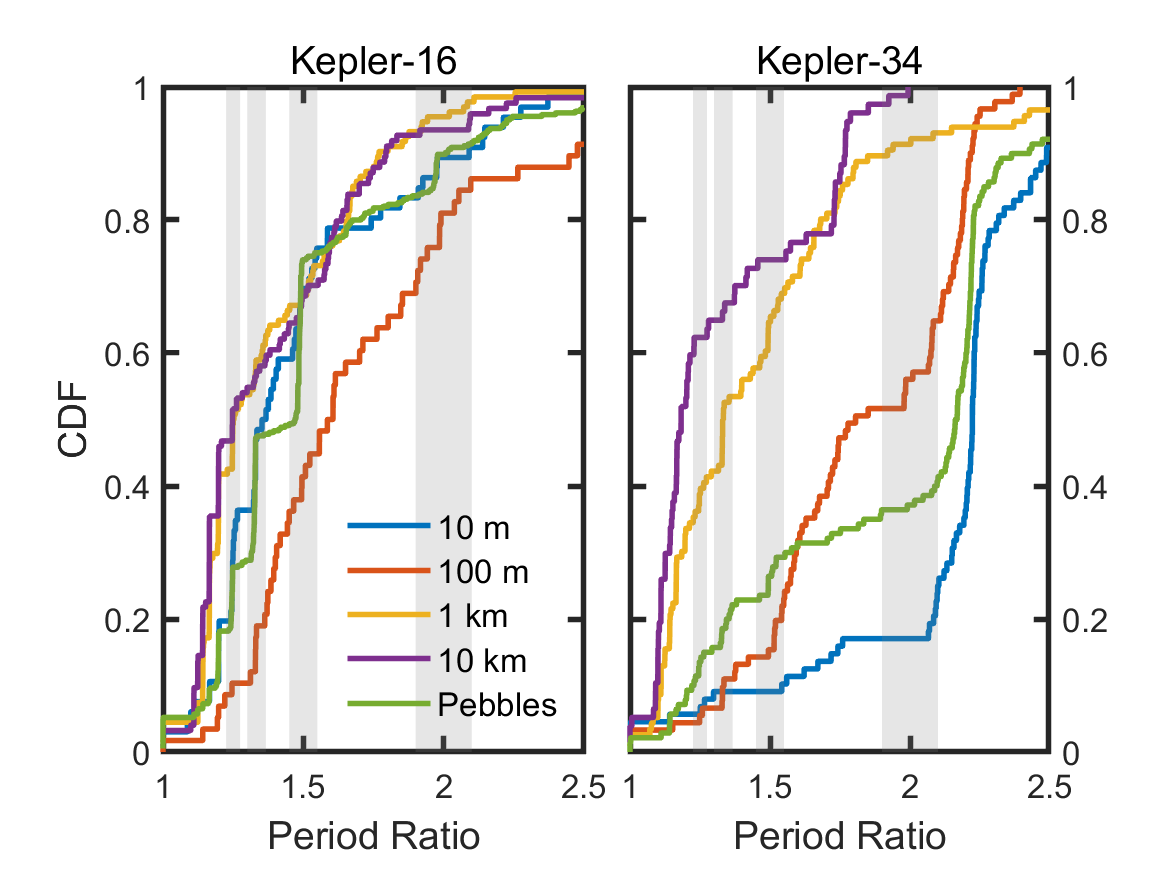}
\caption{Cumulative distribution function of planet period ratios for all planets with periods less than 3 yr and masses greater than 1$\me$ around Kepler-16 (left-hand panel) and Kepler-34 (right-hand panel). The grey shaded regions show the areas around the main first-order resonances, e.g. 2:1, 3:2, etc. The colours show distributions for different  planetesimal sizes: 10m (blue), 100m (red), 1km (yellow) and 10km (purple). The green line shows a similar distribution for planets that formed through pebble accretion \citepalias{Coleman23}.}
\label{fig:resonances}
\end{figure}

Whilst resonant pairs are found in our formed planetary systems, with a variety of properties, they are not the most common outcome since most planet pairs in our simulations are not in resonance. Figure \ref{fig:resonances} shows cumulative distribution functions for the period ratios of planets with orbital periods $\le3$yr around Kepler-16 (left-hand panel) and Kepler-34 (right-hand panel). The results from the pebble accretion scenario \citepalias{Coleman23} are shown in green, whilst the other colours represent planets formed through different planetesimal sizes. The grey patches on both panels highlight regions where the common first order resonances (e.g. 2:1, 3:2, etc) reside where planets in those regions may be in resonance. As can be seen on the left panel for Kepler-16 there is a continuous distribution of period ratios for most planetesimal sizes, with only a few planets in the regions of possible resonance. Indeed, between 12--35$\%$ of planet pairs are in resonance, depending on planetesimal sizes. However, whilst resonances are uncommon for planets formed through planetesimals, a large number of resonant pairs exist in the planet distribution formed through pebble accretion even though those systems were evolved for longer. Indeed, 74$\%$ of pairs of planets are in resonance as shown by the green line, the majority of these being in either the 3:2 or the 4:3 resonances. The increase in the prevalence of resonances is down to the reduced N-body interactions that the pebble accreting planets experience since there are typically few planets remaining in the system after the circumbinary discs have fully dispersed and the initial phase of N-body instabilities have occurred. On the contrary, for the distributions of planets formed through planetesimal accretion, in addition to the remaining planets, there are also often large quantities of planetesimals left over at the end of disc lifetimes, that whilst low in mass, are capable of slowly disrupting resonances since they can act to perturb the planets away from their stable equilibrium points within the resonances, i.e. increasing their amplitudes of libration until the planets drift out of resonance. This scenario occurs more frequently in the simulations with larger planetesimals, where the planetesimal distributions have not been fully depleted through aerodynamic drag or accretion.

Moving to the right-hand panel of Fig. \ref{fig:resonances}, which shows the period ratio distributions for the populations around Kepler-34, there is clearly a larger variety of period ratios than that seen around Kepler-16. This is due to larger numbers of massive planets, that act to further destabilise resonant chains and resonances between planets, as well as increasing the mutual distances between planets required for stable orbits. This is especially the case for the distributions formed through smaller planetesimals or pebbles where accretion efficiencies are high as seen above, multiple giant planets are able to form. With the increase in dynamics, this then leads to fewer pairs of planets in resonance, where for the 10m and 100m planetesimal sizes, only 6\% and 12\% of planets are in resonance, similar to that found in the pebble accretion scenario (16\% in resonance). On the other hand, the distributions formed by larger planetesimals formed less massive planets, allowing tighter configurations and more planets in resonance, 29\% and 26\% for 1km and 10km planetesimal sizes respectively.

\begin{figure*}
\includegraphics[scale=0.55]{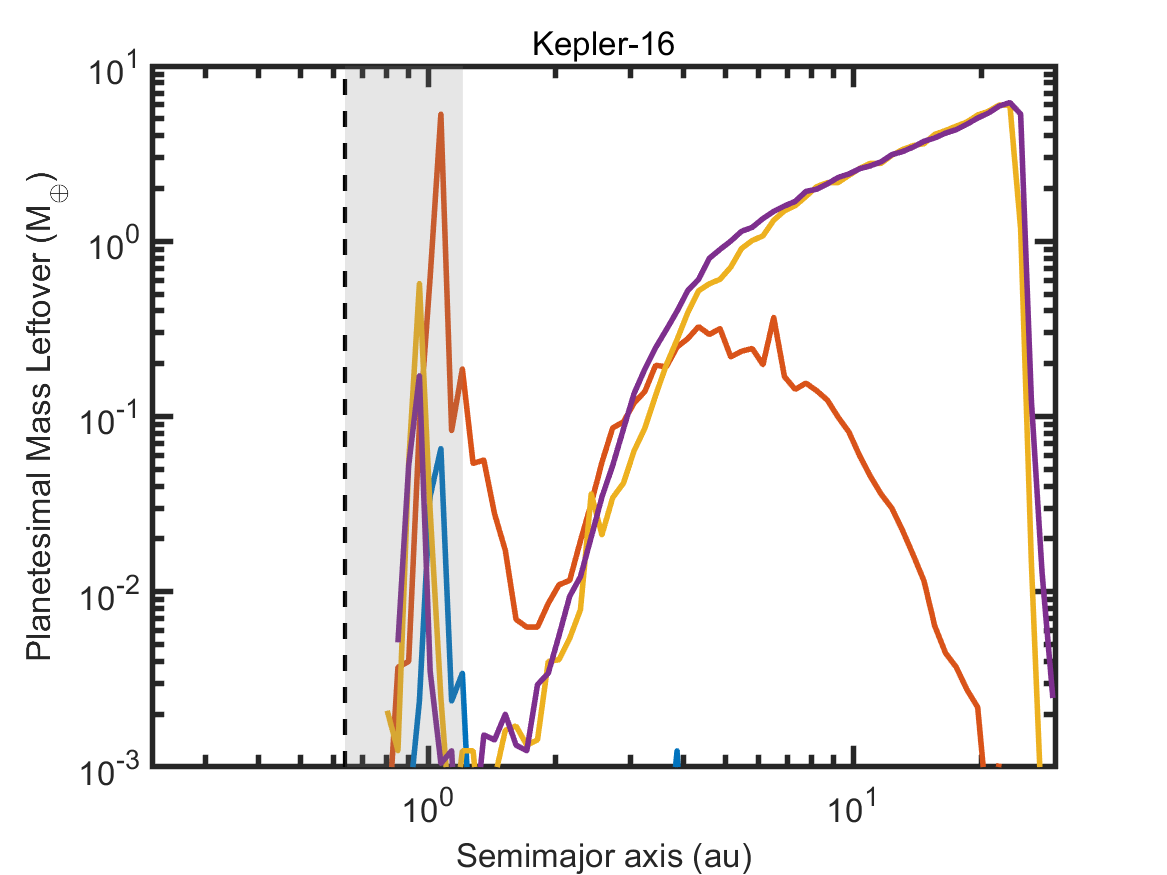}
\hspace{0.5cm}
\includegraphics[scale=0.55]{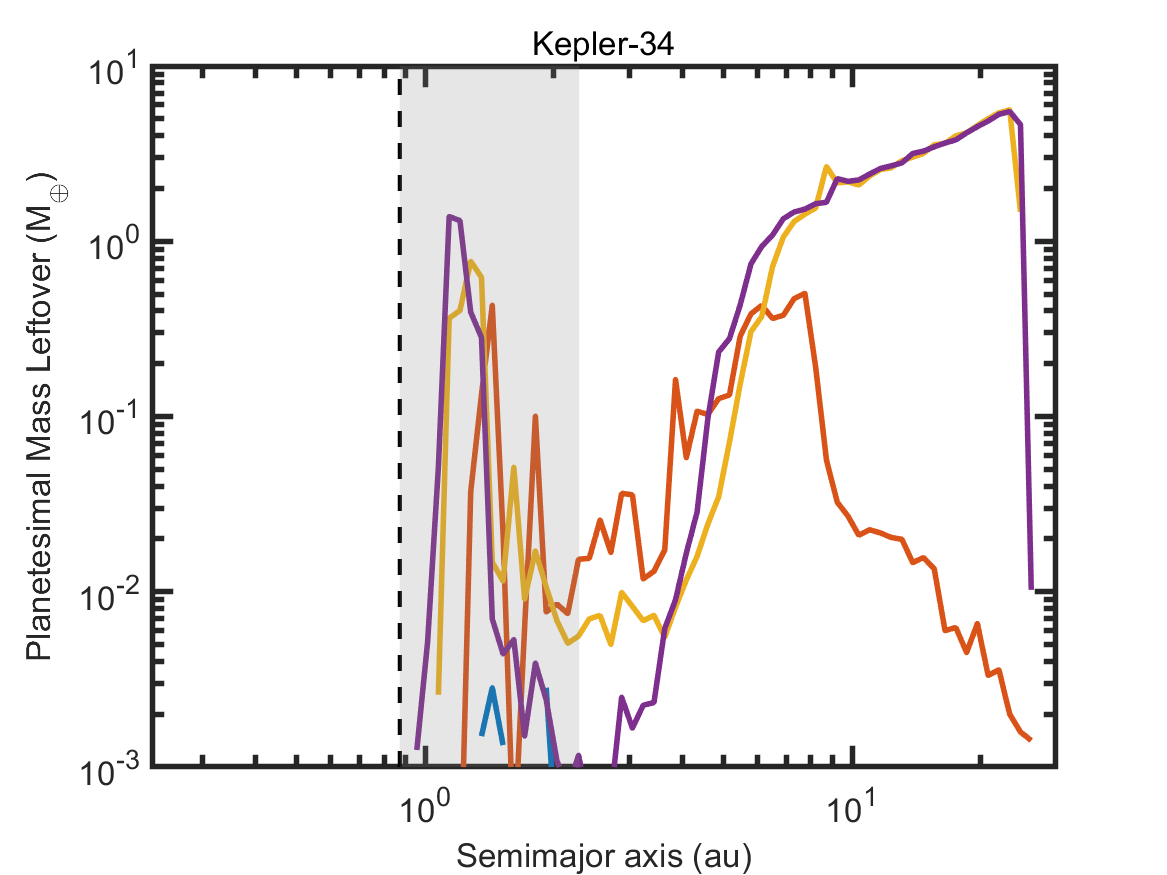}
\caption{Profiles showing the average radial distribution of leftover planetesimals around Kepler-16 (left-hand panel) and Kepler-34 (right-hand panel). The black dashed line denotes the dynamical stability limit \citep{Holman99}, with the grey shaded region representing the region out to the cavity apocentre. The different colours represent the averaged profiles from simulations with different planetesimal sizes: 10m  (blue), 100m (red), 1km (yellow), and 10km (purple).}
\label{fig:pltml_leftover}
\end{figure*}

\subsection{Remaining Planetesimal Distributions}

In addition to the planetary systems remaining at the end of the simulations, there also exists the remaining planetesimal distributions. Above, we showed that the planetesimal size directly contributed to their accretion efficiencies, with small 10m planetesimals being accreted extremely efficiently, whilst 10km planetesimals were the opposite. This accretion efficiency will undoubtedly affect the remaining planetesimal distributions. Figure \ref{fig:pltml_leftover} shows the remaining mass in planetesimals as a function of their semimajor axis for the average simulation around Kepler-16 (left-hand panel) and Kepler-34 (right-hand panel). Planetesimal sizes are represented by different colours, showing 10m (blue), 100m (red), 1km (yellow), and 10km (purple). The dashed line denotes the outer edge of the region of dynamical instability, whilst the grey patch shows the cavity region up to the cavity apocentre.

It is clear from the blue line in both panels of Fig. \ref{fig:pltml_leftover} that very few 10m planetesimals remain, as expected since they were efficiently accreted by growing planets. Indeed, for the average simulation with 10m planetesimals, only 0.12$\me$ remained around Kepler-16, and $0.01\me$ around Kepler-34, with $>95\%$ of those planetesimals being located around the cavity. As the planetesimal size increased, Fig. \ref{fig:pltml_leftover} shows that greater quantities of planetesimals remained. These were typically situated in two regions, around the cavity, and further out in the disc where they did not have sufficient time to migrate in towards the central cavity. Interestingly this resulted in a gap between the two populations, just exterior to the cavity apocentres, with those planetesimals that reached this region being able to drift through and become trapped at the cavity edge, whilst those that did not reach it, remaining stranded further out in the disc after the final disc dispersal. For 100m, planetesimals, the red line shows that on average, a large mass of planetesimals were located around the cavity region at the end of the simulations, with a more disperse population situated further out $>2\au$. Here, for Kepler-16, the total planetesimal mass amounted to 11.34$\me$, with 6.48$\me$ located around the cavity region. For Kepler-34, only 4.95$\me$ remained on average across the whole disc with $0.91\me$ situated around the cavity region. Moving to the larger 1km, and 10km planetesimals, it is clear from Fig. \ref{fig:pltml_leftover} that the distributions are similar in both their location and their abundances, especially in the outer regions of the discs. Indeed, their average remaining masses was equal to 85.65$\me$, and 91.44$\me$ respectively for Kepler-16, and 72.5$\me$ and 78.46$\me$ respectively for Kepler-34. Around Kepler-16, $<1\me$ in total were situated around the cavity region, whilst for Kepler-34 there was $2.34\me$ and $3.46\me$ of planetesimals around the cavity on average. This further highlights their difficulty at being accreted, due to their lack of mobility and large relative velocities. Over time, these remaining planetesimal discs will undergo mutual collisions and would grind down to smaller sized planetesimals and particles creating observable debris discs.

\section{Summary and conclusions}
\label{sec:conclusions}

In this work, we have explored the formation of circumbinary planets and planetary systems within systems similar to Kepler-16 and Kepler-34. We used an updated version of the \textsc{mercury6} $N$-body code including the effects of the central binary, and coupled to this a self-consistent 1D viscously evolving disc model containing prescriptions for planet migration, accretion of gaseous envelopes and disc removal through photoevaporative winds. To account for the eccentric precessing cavity carved by the binary stars, we adjusted the viscous $\alpha$ parameter to evacuate the inner gas disc, similar to that observed in 2D hydrodynamical models. We also included prescriptions for the gravitational torque exerted by the precessing, eccentric circumbinary disc, and the role of non-Keplerian gas velocities on planetesimal gas drag rates. Whilst we focussed on forming planets through planetesimal accretion in the Kepler-16 and Kepler-34 systems, we also compared our results to previous work that used pebble accretion to form such planets. The main results from our study are summarised below.

(1) The main sites of accretion for planets depend on the planetesimal size. Small planetesimals, such as 10m or 100m in size are able to be accreted in the outer regions of the circumbinary discs due to their low relative velocities to planets. The other main accretion site is the region around and just exterior to the central cavity, where planetesimals of all sizes are found to congregate after experiencing gas drag, as well as after being forced to migrate there as members of resonant chains. For 100m sized planetesimals, such chains are frequent, allowing planets to quickly accrete the planetesimals when the chains go unstable as the resonant chains reach the central cavity region where migration traps exist.

(2) Small planetesimals, e.g. 10m or 100m, are capable of forming planets similar to that observed for Kepler-16b and Kepler-34b. Most planets that form from larger planetesimals do not grow massive enough to accrete significant gaseous envelopes, reducing their ability to form planets similar to Kepler-16b and Kepler-34b. These outcomes are similar to what is found to occur around single stars where large planetesimals cannot reproduce observed exoplanets \citep{ColemanNelson16}, whilst smaller planetesimals are capable of doing so.

(3) More massive planets are able to form around Kepler-34 due to the increased size of the cavity, forcing planets to halt their migration further away from the zone of dynamical instability. This reduced the likelihood of ejection for those planets as they slowly accreted gas, before undergoing runaway gas accretion. For Kepler-16, the edge of the cavity is located closer to the central stars, providing planets with the possibilities of easily being ejected should they be perturbed through mutual interactions into the zone of dynamical instability. This resulted in fewer giant planets forming around Kepler-16, even though there was sufficient solid and gaseous material available.

(4) When comparing our results to previous simulations including pebble accretion, we find that the evolution and outcomes of the simulations with small planetesimals, 10m or 100m, were similar to that found when including pebble accretion. This highlights the similar accretion efficiencies between the accretion of those sizes. Specifically, we found the mass distributions from the accretion of of 100m sized planetesimals around Kepler-34 was similar to that by pebble accretion. We therefore conclude that circumbinary planet formation models via either pebbles or small 10m or 100m sized planetesimals are indistinguishable from one another, whereas formation via larger planetesimals provides noticeable differences since they fail to reproduce planets similar to those observed.

(5) Whilst this work focussed on forming planets around Kepler-16 and Kepler-34, we also find that there are significant quantities of planetesimals remaining at the end of the simulations. In the outer disc regions, the majority of the larger planetesimals (1km and 10km) remained and would ultimately form debris discs, whilst for 100m sized planetesimals, a large number of them had drifted inwards or been accreted, and so their populations were reduced. For 10m sized planetesimals, there were few planetesimals left due to their mobility and accretability.

(6) Similar to previous works, we find that for both Kepler-16 and Kepler-34, planets are ejected through interactions with the central stars, with their frequencies depending on the size of the planetesimals. This dependency is due to more massive planets forming form smaller planetesimals, and so gravitational interactions are more frequent, allowing more planets to interact with the central stars and be ejected. For Kepler-16, we find that for planets formed through smaller planetesimals, between 2.68--3.14 planets above an Earth mass are ejected on average. For Kepler-34, this drops to between 1.06 and 1.3, since the planets stall at the cavity edge, situated further away from the region of dynamical instability where planets can interact with the central stars. The ejection rates are also found to be similar to those if the planets formed through pebble accretion, where \citetalias{Coleman23} found that 3.76 and 1.38 planets above an Earth mass are ejected on average around Kepler-16 and Kepler-34 respectively. For larger planetesimals, few planets are ejected from the systems, especially Kepler-34, indicating that should a large population of free-floating planets exist, then they would not have formed through the accretion of large planetesimals.

The simulations we have presented here show that circumbinary planets akin to Kepler-16b and Kepler-34b can easily form through the planetesimal accretion scenario in circumbinary discs. The outcomes when planets form through small planetesimals is similar to that found from previous studies forming the planets through pebble accretion, showing they have similar accretion efficiencies. However, this work, as well as that previously exploring pebble accretion, have not explored whether a hybrid pebble/planetesimal scenario yields similar results or can better match observed circumbinary systems. Whilst such a question is beyond the scope of this study, other work has used a hybrid approach to explore the formation of free-floating planets in circumbinary systems \citep{Coleman24FFP}, showing that circumbinary systems are efficient producers of ejected planets, as shown in this work as well, whilst a follow-on study showed that circumbinary systems may be the dominant producer of such planets \citep{Coleman25FFP}. However, those works did not explore how the populations of the remaining bound planets compared to that for the pebble or planetesimal accretion scenario. Additionally, they did not explore how different binary orbital and environmental parameters affect such populations, of which also applies here where we only studied planet formation around the Kepler-16 and Kepler-34 systems.

In future work, we will explore how binary parameters such as combined stellar mass, mass ratio, and orbital separations/eccentricities affects the formation of circumbinary planets and how their resultant populations depend on those parameters. These populations can then be compared with the observed population of circumbinary planets, that should increase through observations from the upcoming PLATO space mission \citep{PLATO-paper}. Additionally, the circumbinary populations can then also be compared to single star populations which can also give hints into planet formation processes as observable properties that are similar or different can be tested with observations of circumbinary planets, as well as the much larger exoplanet population around single stars.

\section*{Data Availability}
The data underlying this article will be shared on reasonable request to the corresponding author.

\section*{Acknowledgements}
GALC acknowledges funding from the UKRI/STFC grant ST/X000931/1.
This research utilised Queen Mary's Apocrita HPC facility, supported by QMUL Research-IT (http://doi.org/10.5281/zenodo.438045).
This work was performed using the DiRAC Data Intensive service at Leicester, operated by the University of Leicester IT Services, which forms part of the STFC DiRAC HPC Facility (www.dirac.ac.uk). The equipment was funded by BEIS capital funding via STFC capital grants ST/K000373/1 and ST/R002363/1 and STFC DiRAC Operations grant ST/R001014/1. DiRAC is part of the National e-Infrastructure. This research received funding from the European Research Council (ERC) under the European Union's Horizon 2020 research and innovation programme (grant agreement n$^\circ$ 803193/BEBOP)

\bibliographystyle{mnras}
\bibliography{references}{}

\label{lastpage}
\end{document}